\documentclass[english]{style}

\providecommand{\ru}[1]{#1}
\makeatletter
\newcommand{\htmlcheckdata}{}
\providecommand{\checkdata}[2][]{%
  \g@addto@macro\htmlcheckdata{\noindent\textbf{#1:} #2\\}%
}
\makeatother

\newcommand{\modelname}{OMNIVIA}

\title{OMNIVIA Technical Report}

\renewcommand{\authorlist}{%
  \authorfont\sffamily\bfseries
  RnD Wave Team
}

\affiliation{DAIMLD}

\abstract{We present \modelname{}, the first open-source Russian omni-modal system for real-time full-duplex dialogue. The system is built on a tandem architecture combining an external language model, \textbf{Thinker}, with a 3B-parameter full-duplex speech model, \textbf{Talker}. While Thinker prepares a response, analyzes a video stream, or invokes external tools, Talker continues interacting with the user. Talker can simultaneously listen and speak, sustain the conversation with short backchannels, and react to interruptions with an \textbf{80~ms} control step. This tandem architecture makes it possible to expand the assistant's intellectual capabilities without retraining the speech model. The system also supports voice cloning from an audio sample. To train Talker, we developed two large-scale data preparation pipelines: one for annotating natural dialogues and another for generating synthetic full-duplex dialogues with modeled backchannels and interruptions. To optimize dialogue dynamics, we developed a reinforcement learning method based on GRPO with frame-level reward assignment, which improves active listening accuracy and reduces interruption reaction time. INT8 quantization and streaming inference optimizations allow running Talker in real time on a single consumer RTX~3080 GPU with \textbf{10~GB of VRAM}. On a Russian adaptation of Full-Duplex-Bench-v2, the system achieved an average score of \textbf{4.48 out of 5} per turn.

\checkdata[\faGithub~GitHub]{\url{https://github.com/ai-forever/russian-omni-duplex}}
\checkdata[\faDesktop~Website]{\url{https://mlrnd.ru/?technology=omnivia}}
}

\begin{document}

\maketitle
\htmlcheckdata

\par\smallskip
{\centering\includegraphics[width=\linewidth,height=0.26\textheight,keepaspectratio]{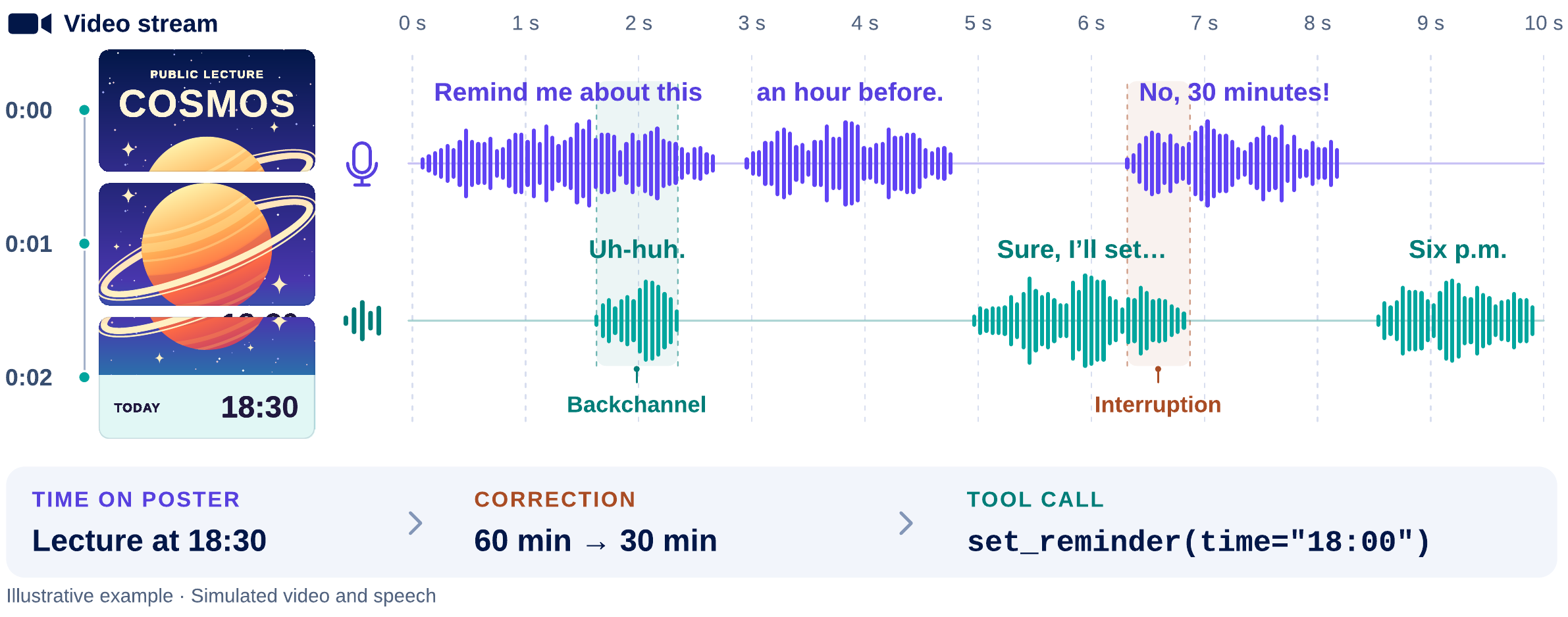}\par}

\clearpage
\setcounter{tocdepth}{2}
\begingroup
\hypersetup{linkcolor=colortheme, linktoc=all}
\tableofcontents
\endgroup
\clearpage

\section{Introduction}
\label{sec:intro}

In traditional half-duplex mode, the user and the voice assistant take turns speaking. In full-duplex mode, the assistant can simultaneously listen and speak~\citep{lu2026speaking}. Even while producing its own response, it must distinguish between short active listening signals (backchannels) and attempts by the user to take the floor. For example, upon hearing ``\ru{угу}'' (``uh-huh''), the assistant can continue its explanation, whereas upon hearing ``\ru{нет, я имел в виду}\ldots'' (``no, I meant\ldots''), it should yield the floor and listen to the clarification.

The appropriateness of a response in spoken dialogue depends on both its content and its timing. A brief pause may indicate that the speaker has finished a thought or is simply searching for words to continue~\citep{heldner2010pauses}. If the voice assistant begins responding too early, it risks cutting off part of the question; the longer it waits to be sure the user has finished speaking, the more noticeable the response latency becomes. Sometimes it is appropriate to react even before the utterance ends: a short backchannel lets the assistant show that it is following the conversation while leaving the floor to the user.

In multimodal dialogue, understanding a request may require jointly considering both what the user says and what they show. Consider the question ``How do I share this file\ldots~read-only?'', asked during screen sharing. From the image, the assistant can identify which application the user is working in, yet the required permission level only becomes clear after a pause. While the system analyzes the image or waits for an external tool call to return, the user may clarify or modify their request. In this work, we study how to preserve a natural conversational pace under variable response preparation times.

We present \modelname{} (Omni-Modal Neural Interactive Voice \& Intelligence Assistant), an open-source Russian omni-modal full-duplex system for real-time dialogue. The core idea is to decouple response content generation from turn-taking and interaction control. A language or vision-language model, \textbf{Thinker}, is responsible for generating the response content, while the speech model \textbf{Talker} ($\approx3$B parameters) processes user speech, synthesizes its own speech, and selects the next action every 80~ms. The two models operate asynchronously: while Thinker prepares a response, Talker continues listening to the user and can immediately react to new input.

To train Talker, we prepared a Russian corpus of full-duplex dialogues. When processing natural conversations, we preserved two synchronized audio tracks---one for each speaker. This makes it possible to determine, for example, whether the speaker continued their turn after a brief acknowledgment from the listener. We supplemented the natural dialogue recordings with synthetic ones in which we explicitly defined the assistant's role and modeled scenarios where the user interrupts to clarify a request.

Our main contributions can be summarized as follows:
\begin{itemize}
    \item \textbf{Modular omni-modal Thinker-Talker architecture.} The text interface between Talker and Thinker makes it possible to swap the language model without retraining the speech component. When visual information is needed, the system passes camera or screen frames to Thinker. Within a single turn, Thinker can sequentially invoke multiple external tools.
    \item \textbf{Two large-scale dialogue data pipelines.} We build an infrastructure for extracting and cleaning natural dialogues while preserving backchannels, as well as a six-stage synthetic generator with interruptions aligned to the recognition point.
    \item \textbf{Decoupled fine-tuning and Reinforcement Learning (RL) for dialogue dynamics.} We demonstrate the effectiveness of frame-level GRPO~\citep{shao2024deepseekmath} on top of a frozen Talker backbone, substantially improving active listening and turn-yielding speed without affecting the acoustic head.
    \item \textbf{Streaming inference and reproducible evaluation.} We implement deployment on an RTX~3080 (10~GB) using CUDA~Graphs and INT8 quantization, and introduce a Russian adaptation of Full-Duplex-Bench-v2 together with an analysis of agreement between automatic and human evaluations.
\end{itemize}
\section{Model Architecture}
\label{sec:architecture}

The architecture of \modelname{} is based on SALM-Duplex~\citep{hu2025salm}, from which we inherited the principle of representing dialogue participants' speech on a shared 80~ms step time grid (12.5~Hz). We improved the original design in three ways: we moved response content generation into a separate \textbf{Thinker} module with a text interface, added support in \textbf{Talker} for independent fine-tuning of speech synthesis and dialogue control, and improved Russian-language support and voice conditioning mechanisms.

\subsection{Decoupling Language and Speech Models}

\begin{figure}[!ht]
    \centering
    \includegraphics[width=1.0\textwidth]{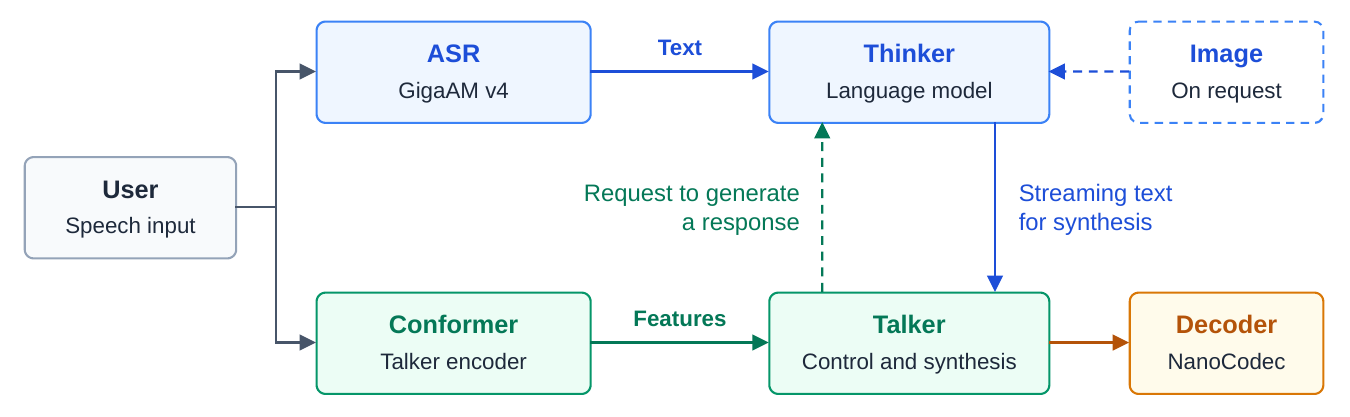}
    \caption{Overall architecture of \modelname{}. User speech is processed in two representations: Talker receives acoustic features, while Thinker receives recognized text. When needed, a camera or screen image is included in the request to Thinker.}
    \label{fig:fd-system}
\end{figure}

One of our key architectural decisions was to separate response content generation from speech interaction control (Figure~\ref{fig:fd-system}). Two models handle these tasks: the \textbf{Thinker} language model generates response content given the dialogue context, while the \textbf{Talker} speech model handles speech synthesis and dialogue dynamics control.

If the user interrupts the assistant, Talker stops synthesis. If the user provides a backchannel, Talker continues synthesizing speech.

This separation is a deliberate engineering trade-off. On one hand, the text interface limits Thinker's direct access to the user's intonation and prosody; on the other hand, it ensures system modularity (enabling local or cloud deployment of Thinker, see Section~\ref{subsec:inference-deployment}), reduces inference cost, and avoids sending raw audio signals to external language model APIs.

\subsection{Streaming Speech Recognition}

To analyze user speech, Talker uses a streaming Conformer encoder~\citep{gulati2020conformer} fine-tuned on Russian speech. Its output frame rate matches Talker's 12.5~Hz grid. Talker detects turn-taking timing from acoustic features such as pauses and intonation, even before speech recognition finishes.

In parallel, the same signal is processed by an automatic speech recognition (ASR) system based on GigaAM~v4 RNN-T~\citep{aisage2026gigaamv4}. Recognized words are passed to Thinker as they are confirmed.

\subsection{Response Text Generation}

After receiving a signal from Talker and confirmation of the latest word from ASR, Thinker generates a response conditioned on the system prompt and dialogue history.

In the multimodal configuration, a vision-language model (VLM) serves as Thinker. Based on the utterance text and dialogue context, a classifier determines whether an image is needed to answer. In so, Thinker receives the latest frame from the user's camera or screen alongside the text.

The response text is streamed to Talker as it is generated. Thanks to the text interface, swapping Thinker does not require retraining the speech model.

\subsection{Speech Synthesis and Dialogue Control in Talker}
\label{sec:fd-talker}

The Talker transformer was initialized with the pretrained weights of the language backbone of Qwen2.5-Omni-3B~\citep{xu2025qwen25omni} and subsequently fine-tuned for speech synthesis and full-duplex dialogue dynamics control.

Both heads of Talker operate on the shared time grid. Every 80~ms, the \textbf{control head} predicts a single token describing the dialogue state or a state transition (Table~\ref{tab:fd-controls}). Simultaneously, the \textbf{acoustic head} predicts four codes from which the decoder reconstructs the corresponding frame of assistant speech.

\begin{table}[!ht]
    \centering
    \caption{Talker control tokens. Indices correspond to the outputs of the control head.}
    \label{tab:fd-controls}
    \small
    \begin{tabular}{@{}cll}
        \toprule
        Index & Class & Interpretation \\
        \midrule
        0 & Waiting & Pause between turns. \\
        1 & User speech & Assistant continues listening to the user. \\
        2 & Start of response (BOS) & Talker requests response text from Thinker. \\
        3 & Assistant speech & Continuation of the current response. \\
        4 & Interruption & User takes the floor; assistant stops speaking. \\
        5 & End of response (EOS) & Assistant finishes its response voluntarily. \\
        \midrule
        6 & Assistant backchannel & Brief reaction without starting a full response. \\
        7 & User backchannel & Brief reaction during which the assistant keeps the floor. \\
        \bottomrule
    \end{tabular}
\end{table}

During overlapping speech, the choice between classes~4 and~7 determines whether to interrupt synthesis. Assistant backchannels (class~6) are generated inside Talker without querying Thinker.

Initially, each head consisted of a single linear layer on top of the shared transformer output vector. In that configuration, fine-tuning to improve synthesis quality inevitably altered the features used for turn-taking detection, and conversely, optimizing dialogue dynamics could degrade speech quality.

\begin{figure}[!ht]
    \centering
    \includegraphics[width=1.0\textwidth]{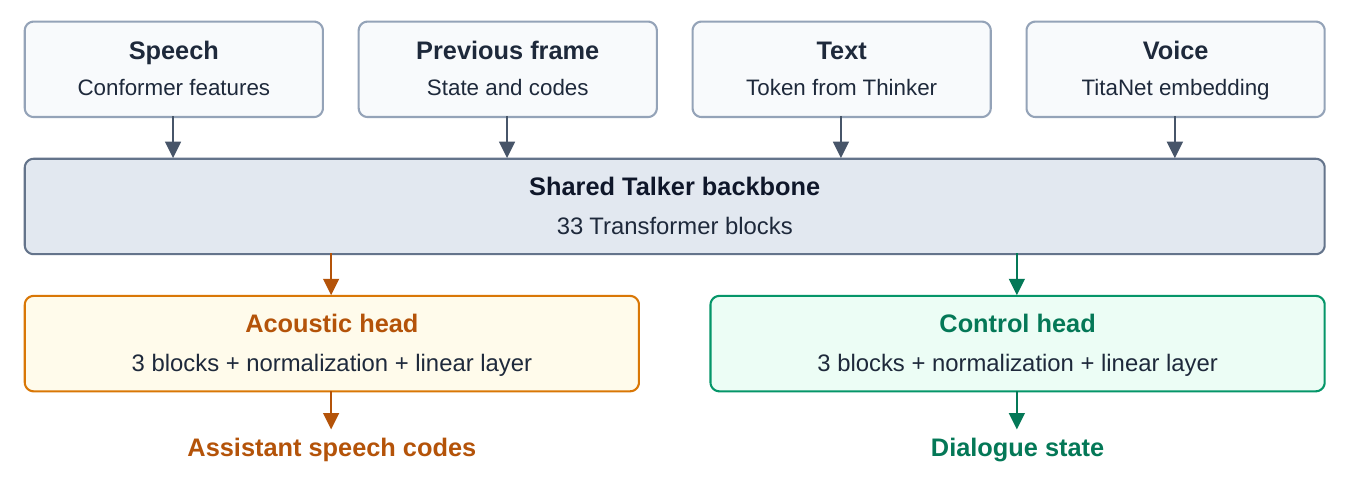}
    \caption{Architecture of Talker. At each step, Talker combines input speech features, the previous frame's state, available response text, and speaker voice information, after which the shared representation is passed to both output heads.}
    \label{fig:fd-talker}
\end{figure}

In the final architecture, the first 33 of the 36 transformer blocks remain shared. Each head contains its own copy of the final three blocks and normalization layer (Figure~\ref{fig:fd-talker}). Adding these three blocks enables independent fine-tuning of the acoustic head for speech synthesis (Section~\ref{subsec:training-separate}) and the control head for dialogue dynamics modeling (Section~\ref{subsec:training-rl}).

\subsection{Audio Codec and Voice Reference}
\label{sec:fd-codec}

The NanoCodec encoder~\citep{casanova2025nanocodec} converts speech into a sequence of vectors at 12.5~Hz. Each vector is split into four feature groups that are quantized independently; the set of discrete values for each group is called a codebook. Talker's acoustic head predicts one code from each codebook in parallel.

Two complementary mechanisms are used to specify and preserve speaker timbre. First, a sequence of NanoCodec codes extracted from a reference speaker recording of up to 20~s is prepended to Talker's context, conveying acoustic and prosodic characteristics through context. Second, a global speaker vector is extracted from the same recording using TitaNet-L~\citep{koluguri2021titanet} and injected at every synthesis step to prevent timbre drift in long dialogues.

\paragraph{Adapting the decoder to utterance onset.}
NanoCodec uses a causal decoder suitable for streaming synthesis, but a \emph{non-causal} encoder. When encoding an offline recording, the encoder has access to subsequent speech, so pause codes before an utterance can carry information about its initial sounds. During streaming synthesis, silence codes are generated before a response begins. To match these conditions, silence codes were prepended before phrase onset in a portion of the training examples.

\paragraph{Sampling rate.}
All input speech analysis modules (Conformer, GigaAM~v4, and TitaNet-L) operate on monophonic audio at 16~kHz, whereas the NanoCodec decoder synthesizes output speech at 22.05~kHz. Data at other sampling rates are automatically resampled to the required rate before being passed to the corresponding modules.
\section{Training}
\label{sec:training}

\begin{figure}[!ht]
    \centering
    \includegraphics[width=1.0\textwidth]{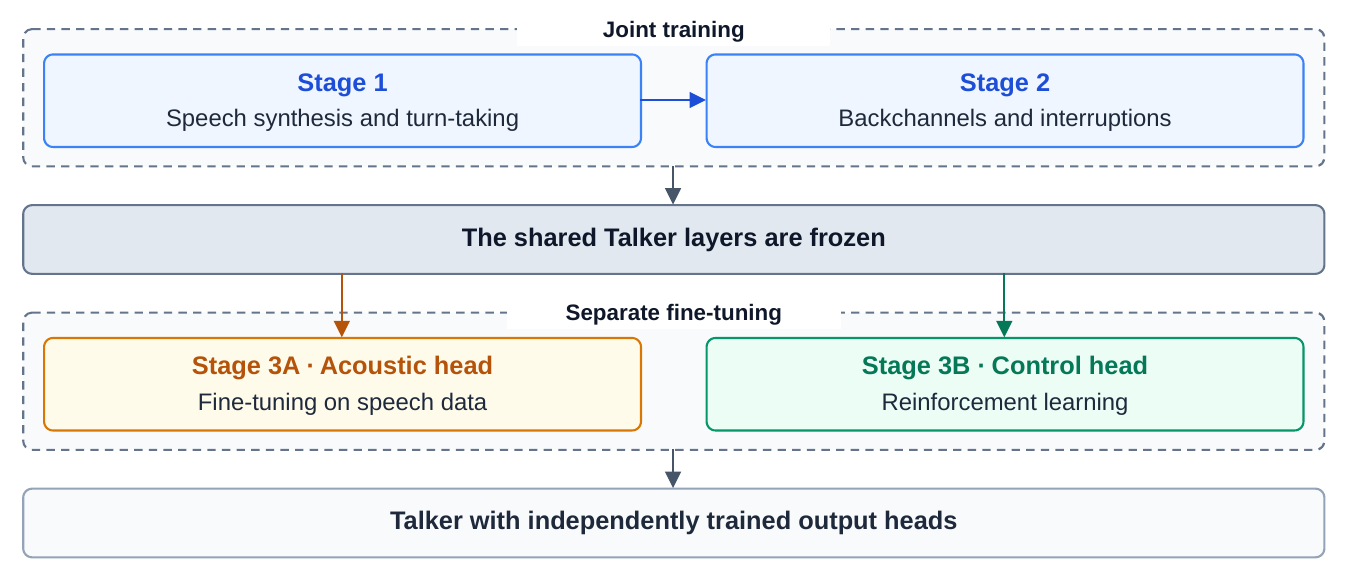}
    \caption{Joint training of Talker followed by decoupled fine-tuning of the two heads.}
    \label{fig:fd-training}
\end{figure}

Talker training combines two objectives. The acoustic head learns to voice Thinker's response text in a target voice, while the control head learns when to enter the conversation, continue responding, or yield the floor. Talker is initially trained jointly on both tasks. The shared transformer parameters are then frozen, and each head is fine-tuned independently. All stages are summarized in Figure~\ref{fig:fd-training}. The training datasets referenced below are described in Section~\ref{sec:dataset}.

\subsection{Stage 1. Base Talker Training}
\label{subsec:training-stage1}

Initially, Talker was trained on dialogues annotated with turn boundaries for both participants. On these data, the model learned to synthesize speech and detect turn-taking timing. The training mix was then augmented with natural speech recordings paired with transcripts, which were used exclusively to train speech synthesis. During the main phase of base training, dialogues were sampled with probability 0.75 and transcribed speech recordings with probability 0.25.

\paragraph{Target tokens.} Speech from both dialogue participants is represented on a shared time grid with an 80~ms step. Each frame of the output audio track corresponds to four NanoCodec acoustic codes and one control token. The codes are extracted from the reference recording of assistant speech, while the control token is determined from the annotations of both tracks. Thus, response onset corresponds to BOS, and continuation corresponds to the ``Assistant speech'' token. Stage~1 uses six classes (0--5 in Table~\ref{tab:fd-controls}).

\paragraph{Loss function.} Let $z_{t,k}$ denote the target acoustic code from the $k$-th NanoCodec codebook, and $c_t$ the target control token at frame $t$. Let $q_{t,k}(z_{t,k})$ and $p_t(c_t)$ be the probabilities assigned by the model to these targets. For a batch of $N$ frames, the loss $\mathcal{L}_{\mathrm{Talker}}$ combines the average cross-entropy across the four acoustic codebooks and a weighted cross-entropy over control tokens:
\begin{equation}
\label{eq:talker-supervised}
    \mathcal{L}_{\mathrm{Talker}} =
    -\frac{1}{N}\sum_{t=1}^{N}\biggl[
      \underbrace{\frac{1}{4}\sum_{k=1}^{4}\log q_{t,k}(z_{t,k})}_{\text{speech synthesis}}
      +\lambda_t\!\underbrace{\vphantom{\frac{1}{4}\sum_{k=1}^{4}}w_{c_t}\log p_t(c_t)}_{\text{dialogue dynamics}}
    \biggr].
\end{equation}
For dialogue frames $\lambda_t=1$, and for transcribed speech recordings $\lambda_t=0$. When a frame lacks a target value, the corresponding term is set to zero. Both terms are normalized by the total number of frames $N$ in the batch. To compensate for class imbalance, class weights $w_{c_t}$ are introduced. Because response completion corresponds to a single EOS token, we set $w_{\mathrm{EOS}}=5$, and $w_c=1$ for the remaining five classes.

\paragraph{Audio codec fine-tuning.}
Additionally, during this stage the codec decoder was fine-tuned to improve Russian speech synthesis quality. The encoder remained frozen to preserve compatibility with Talker's acoustic head.

\subsection{Stage 2. Modeling Overlapping Turns}
\label{subsec:training-stage2}

The goal of Stage~2 is to teach Talker to distinguish an interruption from a user backchannel and to choose appropriate moments for its own backchannels without seizing the floor. Synthetic full-duplex dialogues containing backchannels and interruptions (Section~\ref{subsec:data-synth}) were added to the base dialogues. These examples were drawn from a corpus of approximately 485k dialogues ($\approx10\text{k}$ hours).

The control token vocabulary was expanded from six to eight classes, adding assistant and user backchannels. In Equation~\eqref{eq:talker-supervised}, the assistant backchannel and EOS tokens were assigned a weight of 5, and the remaining six classes a weight of 1.

\paragraph{Training parameters.} Both stages used 32 H100 GPUs under Distributed Data Parallel (DDP) in BF16 precision. The audio codec and Conformer encoder remained frozen. Total audio duration per batch was capped at 120~s per GPU, with gradients accumulated over four steps before each parameter update.

We used the AdamW optimizer with $\beta_1=0.9$, $\beta_2=0.98$, and zero \emph{weight decay}. Over the first 500 steps, the learning rate warmed up linearly to $10^{-4}$ and then decayed following a cosine schedule. The global gradient norm was clipped to 1. Training ran for 66.5k iterations.

\subsection{Stage 3A. Decoupled Fine-Tuning of Speech Synthesis and Dialogue Dynamics}
\label{subsec:training-separate}

Upon completion of Stage~2, each head received its own copy of the final three transformer blocks (Figure~\ref{fig:fd-talker}). The parameters of the first 33 blocks were frozen.

During speech synthesis fine-tuning, only the three blocks of the acoustic head, its normalization layer, and its output projection were updated. Across all data types, only the acoustic term of Equation~\eqref{eq:talker-supervised} was applied ($\lambda_t=0$).

When fine-tuning the acoustic head, synthetic full-duplex dialogues (Section~\ref{subsec:data-synth}) were sampled with probability 0.8, and natural dialogues (Section~\ref{subsec:data-natural}) with probability 0.2. From the natural dialogues, we selected segments that were free of unreliable regions and contained at least one lexical backchannel.

\subsection{Stage 3B. Reinforcement Learning for the Control Head}
\label{subsec:training-rl}

Reinforcement learning was used to optimize the control head. The goal of this stage is to teach Talker to distinguish an intra-turn pause from utterance completion, time backchannels appropriately, and yield the floor during interruptions. To this end, multiple continuations were sampled from the same dialogue fragment, and rewards were computed from both control tokens and the resulting synthesized speech.

\paragraph{Initialization and policy parameterization.}
We first used RL to train only the linear projection at the output of Talker's transformer. We used the resulting weights to initialize the linear projection in the separate control branch described in Section~\ref{subsec:training-separate}. We then trained this projection jointly with copies of the final three transformer blocks. Talker's shared backbone (33 blocks), the acoustic branch, and Thinker remained frozen throughout RL training.

Every 80~ms, the control head computes a probability distribution over the eight tokens:
\begin{align}
 u_t &= \operatorname{Norm}\left(F_\theta(h_{1:t})_t\right), \nonumber\\
 \pi_\theta(\cdot\mid h_{1:t})
 &= \operatorname{softmax}\left((Wu_t+b_t)/T\right).
 \label{eq:fdrl-policy}
\end{align}
Here $h_t\in\mathbb{R}^{2048}$ is the output of Talker's shared backbone, $F_\theta$ denotes the three copied blocks, $W\in\mathbb{R}^{8\times2048}$ is the linear projection matrix, and $T$ is the distribution temperature. Training rollouts were generated with temperature $T=1.25$.

At each frame, the controller checked whether the action selected by the control head was permissible given the current dialogue state. By ``controller'' we mean a fixed set of streaming decoding rules. For example, while Talker was waiting for a response from Thinker, the controller disallowed initiating a backchannel.

To increase the number of rollouts containing backchannels, the bias vector $b_t$ boosted the assistant backchannel logit (class~6 in Table~\ref{tab:fd-controls}) by $0.5$ on frames where the controller allowed that reaction. Backchannels were blocked during the first three seconds of dialogue; full responses were unaffected by this restriction.

\paragraph{Reward assignment.}
Optimization used Group Relative Policy Optimization (GRPO)~\citep{shao2024deepseekmath}. Each reward component was normalized separately within the group of continuations generated from a single fragment. Following HiPLEX~\citep{jung2026hiplex}, the reward for a speech event was attributed to the actions that triggered it. For instance, if a backchannel was voiced, its onset token received the reward; holding a backchannel in silence yielded no additional reward.

Let $R_{ik}$ be the value of component $k$ for continuation $i$, and $M_{ik}$ the set of frames associated with it. The advantage $A_{ik}$ and total action weight at frame $t$ were defined as:
\begin{align}
 A_{ik} &= (R_{ik}-\mu_k)/\sigma_k, \nonumber\\
 c_{it} &= \sum_{k:\,t\in M_{ik}}\frac{w_k A_{ik}}{|M_{ik}|}.
 \label{eq:fdrl-credit}
\end{align}

Here $\mu_k$ and $\sigma_k$ are the group mean and standard deviation, and $w_k$ is the component weight. When $\sigma_k$ was negligible, the advantage was set to zero. Dividing by the frame count keeps the event weight invariant to its duration.

For a sampled token, $r_{it}$ denotes the ratio of its current probability to its rollout probability. The loss for a single fragment is:
\begin{align}
 S(r,c)&=\min\{rc,\operatorname{clip}(r,0.8,1.2)c\},\nonumber\\
 K_i &= \frac{1}{N_i}\sum_t
 D_{\mathrm{KL}}(\pi_{\theta,it}\Vert\pi_{\mathrm{ref},it}),\nonumber\\
 \mathcal L &= \frac{1}{G}\sum_i\biggl[0.02 K_i-
               \sum_t S(r_{it},c_{it})\biggr]+\mathcal L_{\mathrm{aux}}.
 \label{eq:fdrl-grpo}
\end{align}
The KL divergence was computed over all eight tokens at each of the $N_i$ continuation frames. The frozen pre-RL model served as the reference policy. The term $\mathcal L_{\mathrm{aux}}$ contains auxiliary objectives controlling utterance start and end timing.

\paragraph{Dialogue dynamics and response content.}
We rewarded short backchannels during user speech, timely transitions from a backchannel to a full response, and resumption of a response after an interruption. We penalized repeated or prolonged backchannels, premature responses during within-turn user pauses, and excessive delays after the user finished speaking. The base penalties for excessive waiting and for waiting after a backchannel saturated at 4~s and 2~s, respectively, with weights of $0.25$ and $0.10$. In the final stage, we also applied auxiliary penalties for these two types of delay, with weights of $0.375$ and $0.20$, respectively.

Thinker generated the response text. Talker's control head decided when to start and stop speaking. A separate language model used the dialogue context and a transcript of the synthesized speech to assess the relevance of the utterance and how fully it addressed the user's request. We assigned the relevance score to the token that initiated the response or backchannel, with a weight of $0.05$. If Talker selected EOS before fully answering the user's request, we applied a penalty with a weight of $0.15$ to that token. We excluded user interruptions from this penalty. If the judge abstained or reported a confidence score below $0.8$, we omitted the corresponding term.

\paragraph{Response onset timing.}
The reward for selecting response start (BOS, class~2 in Table~\ref{tab:fd-controls}) depended on request timing. If no new recognized user words were available when BOS was selected, the controller rejected the response-start request. Reward was granted only if Talker independently selected BOS, the controller accepted the request, and the response was voiced before the user began speaking again.

Let $d$ denote the time in seconds elapsed from the end of the user's utterance to the current frame, as determined by annotations and voice activity detection. Let $f(d)=[1+\max(0,d-0.5)]^{-1}$. The action contribution is then:
\begin{equation}
 q_{it} =
 \begin{cases}
 f(d) & \text{BOS with response},\\
 f(d+0.08)-f(d) & \text{wait},\\
 0 & \text{otherwise}.
 \end{cases}
 \label{eq:fdrl-delay}
\end{equation}
Within the first 500 ms, all valid requests received equal reward. Thereafter, each additional waiting frame incurred a penalty. Frames with an active backchannel, ambiguous user voice activity, or pending Thinker responses were excluded. Resumption of user speech stopped the timer. If two consecutive frames of new user speech were detected after an EOS and a pause within the same fragment, the timer restarted for the next turn.

Only when computing this term did we merge classes 0 (``Waiting''), 1 (``User speech''), and 7 (``User backchannel'') from Table~\ref{tab:fd-controls} into a single “continue waiting” action. On the frames under consideration, a response had not yet started, and none of these tokens initiated a request to Thinker. For all other objectives, the classes retained their original definitions.

Let $p_t(k)$ denote the probability of class $k$ at frame $t$. We obtain a binary distribution by summing the probabilities of the three classes and renormalizing the resulting probabilities:
\begin{equation}
 \widetilde p_t(\mathrm{BOS}) =
 \frac{p_t(2)}{p_t(2)+p_t(0)+p_t(1)+p_t(7)}, \qquad
 \widetilde p_t(\mathrm{wait}) = 1-\widetilde p_t(\mathrm{BOS}).
 \label{eq:fdrl-bos-wait}
\end{equation}
For the selected action, $\tilde r_{it}$ denotes the ratio of its normalized probability under the current policy to that during rollout~$i$. Its contribution to $\mathcal L_{\mathrm{aux}}$ was:
\begin{equation}
 \mathcal L_{\mathrm{BOS}}
 =-\frac{0.10}{G}\sum_{i,t} S(\tilde r_{it},q_{it}).
 \label{eq:fdrl-bos}
\end{equation}
\paragraph{Training parameters.}
In the final stage, we made one pass over 400~dialogue fragments on 24~H100 GPUs. We sampled $G=8$ continuations per fragment for the backchannel task and $G=4$ for all other tasks. Each batch contained eight fragments and all their continuations, yielding 50 weight updates. We assigned a weight of $1.5$ to fragments from the backchannel task and $1$ to the rest. The learning rate was $10^{-6}$ for the copied blocks and $5\times10^{-6}$ for the linear projection. We clipped the gradient norm to $0.5$.
\section{Inference and Deployment}
\label{sec:inference}

System inference is organized around Talker's fixed 80~ms (12.5~Hz) step while the Thinker language model runs asynchronously. Below we describe the inter-module communication protocol, streaming inference optimizations, and validated deployment configurations.

\subsection{Asynchronous Talker-Thinker Interaction}
\label{subsec:inference-async}

\begin{figure}[!ht]
\centering
    \includegraphics[width=1.0\textwidth]{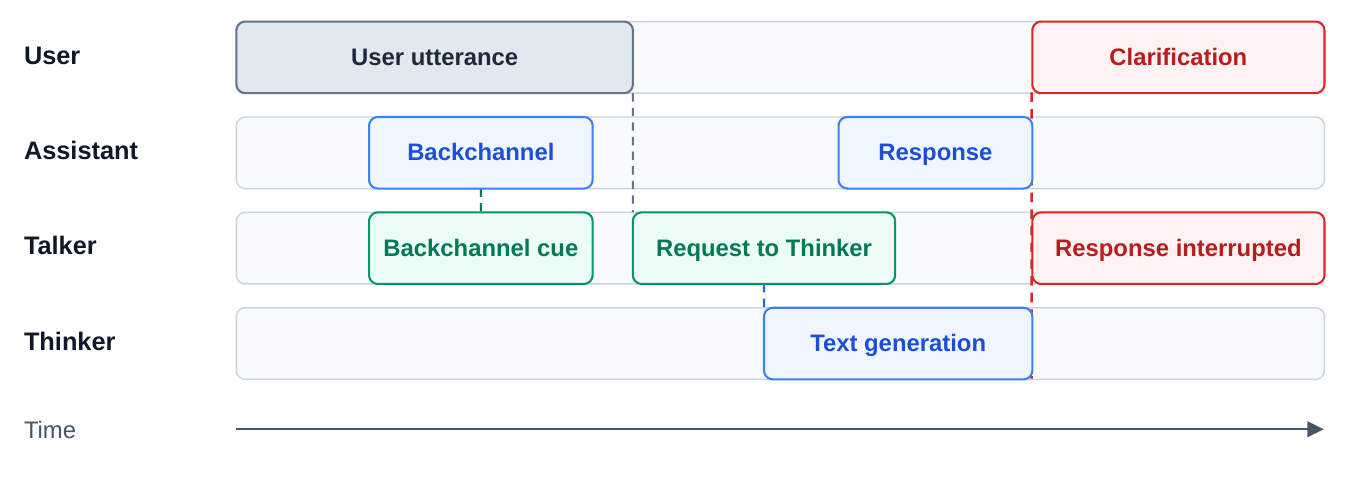}
    \caption{Timeline diagram of a full-duplex dialogue. Assistant backchannels are generated without querying Thinker. A user clarification stops synthesis and generation of the current response. Durations are illustrative.}
    \label{fig:fd-timeline}
\end{figure}

Audio stream processing in Talker and text generation in Thinker run asynchronously (Figure~\ref{fig:fd-timeline}). While waiting for a response from the language model, Talker continues analyzing user speech every 80~ms and can cancel the request if the user resumes speaking.

As response chunks arrive from Thinker, they are normalized and streamed into Talker. Synthesis can begin before text generation completes. Upon interruption, Thinker's history retains only the portion of the response that Talker had already accepted for synthesis. If Talker decides to emit a backchannel while awaiting a response or during user speech, it is generated locally without querying Thinker.

\subsection{Streaming Audio Processing}
\label{subsec:inference-streaming}

Talker's acoustic context and Thinker's text history are stored separately. During a pause, Talker's context can be trimmed while preserving the voice reference, whereas the language model retains access to the history of prior turns.

CUDA~Graphs are used for the Conformer encoder, the feature adapter between Conformer and Talker, the Talker transformer, and the NanoCodec decoder. Each module's sequence of operations is recorded once and replayed on the GPU as new frames arrive, reducing CPU launch overhead.

\subsection{INT8 Quantization of Talker Weights}
\label{subsec:inference-quantization}

Most of Talker's parameters reside in the linear layers of the shared transformer backbone. Symmetric INT8 quantization with per-output-channel scaling is applied to these weights, reducing their memory footprint by nearly half compared with BF16. The weights of both output heads (three blocks and a linear layer each) and the audio codec remain in BF16 to preserve synthesis quality and dialogue control accuracy.

Talker was validated in this configuration on an NVIDIA GeForce RTX~3080 with 10~GB of VRAM, with Thinker running on a separate server.

\subsection{Tool Calling}
\label{subsec:tool-calling}

To extend Thinker's capabilities, we implemented an external tool-calling mechanism. Along with dialogue history, the model receives descriptions of available functions and their parameters in JSON Schema format. Based on the user's request, Thinker decides whether a function call is needed and produces arguments that are validated against the schema before execution.

The result is appended to the language model's context as a message with role \texttt{tool} and the corresponding call ID. Multiple sequential tool calls are supported within a single turn, including calls that depend on results from earlier computations.

Tool calls execute in a separate thread, allowing incoming audio processing to continue while awaiting results. To reduce perceived latency, Talker can utter a brief introductory phrase matched to the selected tool and then continue the response once the result arrives.

For example, when a user asks ``Solve the equation x squared minus five x plus six equals zero,'' Thinker emits a call to \texttt{knowledge\_\_solve\_math} with arguments \texttt{\detokenize{{"expression": "x^2 - 5*x + 6", "operation": "solve"}}}. While the computation runs, Talker says ``One second, let me check the calculation,'' and then voices the answer formed from the result: ``The roots of the equation are two and three.''

\subsection{Deployment Schemes}
\label{subsec:inference-deployment}

\begin{figure}[!ht]
    \centering
    \includegraphics[width=1.0\textwidth]{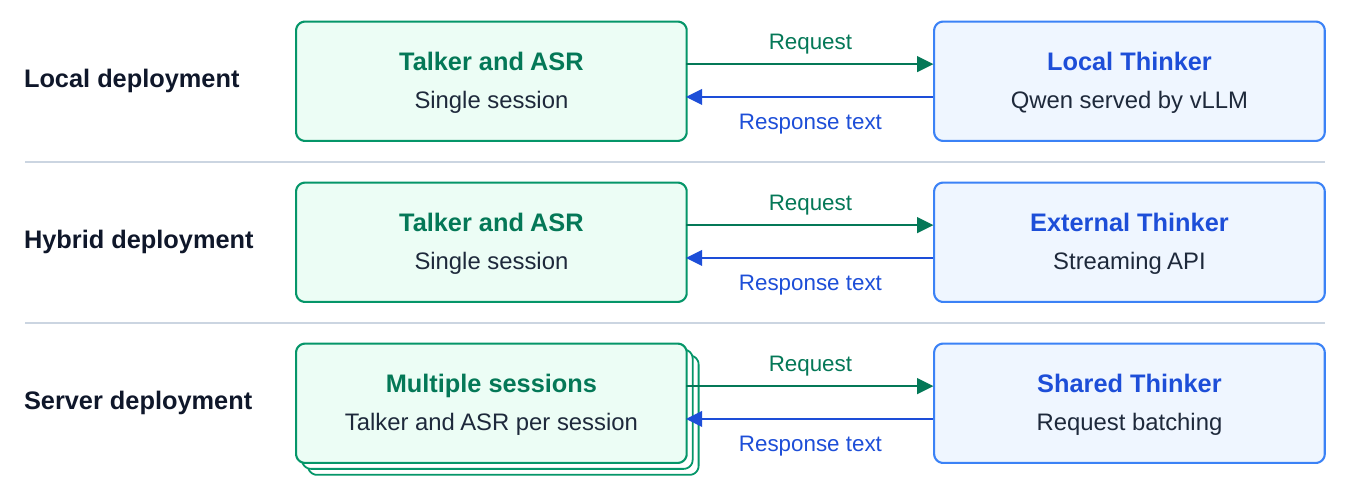}
    \caption{Deployment schemes for the speech and language models. The upper arrow in each pair denotes sending a request to Thinker and the lower arrow denotes the streamed response text.}
    \label{fig:fd-deployment}
\end{figure}

Separate streaming ASR and Talker states are maintained for each user session. Because text generation is triggered only on demand, a single Thinker instance can serve multiple concurrent dialogues. Depending on privacy, cost, and scalability requirements, one of three deployment configurations are supported (Figure~\ref{fig:fd-deployment}).

\paragraph{Local scheme.} All components run on a single machine. In the demo application, the browser exchanges audio with the server over WebSocket. Any local LLM or VLM can serve as Thinker (for instance, our validated configuration uses a Qwen-family model served via vLLM). Talker and Thinker can share a single GPU or run on separate devices.

\paragraph{Hybrid scheme.} Speech processing and synthesis run locally, while requests to Thinker are forwarded through a streaming API. Only dialogue text and, when needed, selected images are sent to the external language model; raw microphone audio never leaves the local device.

\paragraph{Server scheme.} Multiple Talker instances share a common Thinker server that batches requests across sessions. In one validated configuration, three GPUs each served a single speech session while a fourth GPU hosted the shared Thinker instance.
\section{Dataset}
\label{sec:dataset}

The quality of a full-duplex dialogue model depends critically on its training data: the model must simultaneously master the natural temporal dynamics of live speech (interruptions, pauses, backchannels, overlapping speech) and maintain the target asymmetric role of an assistant. To achieve this, we built complementary data preparation pipelines. Sections~\ref{subsec:data-natural}--\ref{subsec:backchannel-pipeline} describe automatic processing and filtering of natural dialogues while preserving spontaneous speech and listener reactions. Section~\ref{subsec:data-synth} describes a six-stage synthetic pipeline that models assistant interaction scenarios, controls the interruption recognition point, and enforces alignment between generated speech and the system prompt.

\subsection{Natural Dialogues}
\label{subsec:data-natural}

\begin{figure}[!ht]
    \centering
    \includegraphics[width=1.0\textwidth]{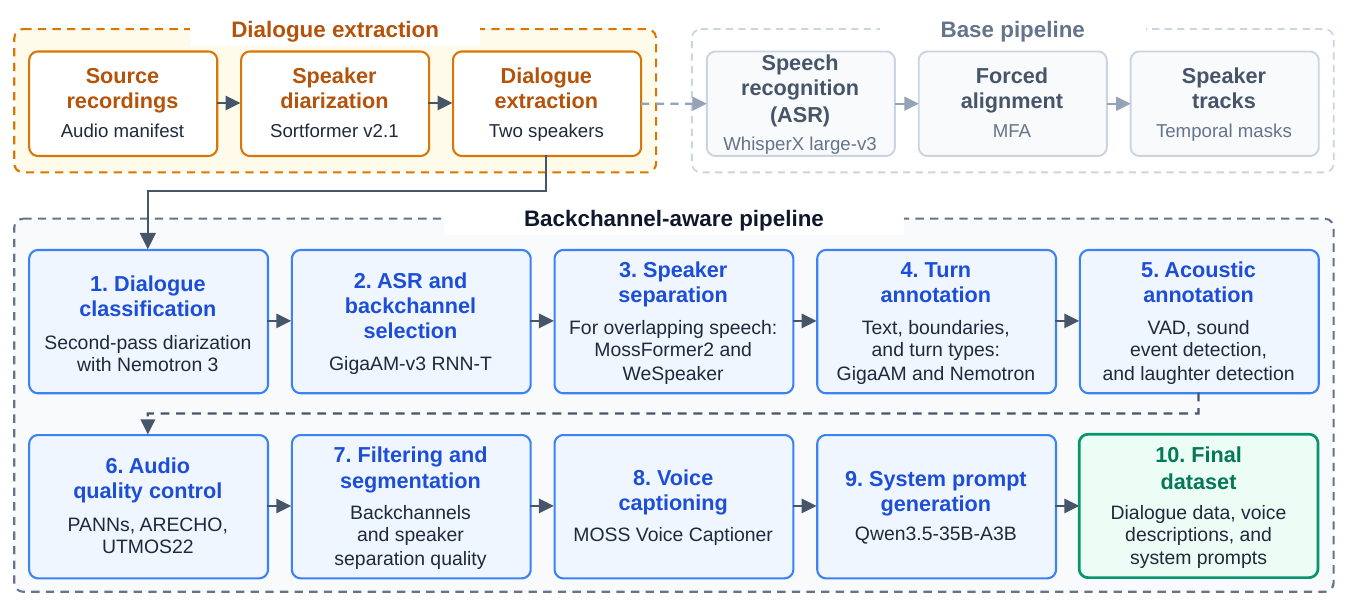}
    \caption{Natural dialogue preparation pipeline. After diarization and dialogue extraction, processing splits into two branches: the base pipeline (Section~\ref{subsec:base-pipeline}) and the backchannel-aware pipeline (Section~\ref{subsec:backchannel-pipeline}). The final corpus consists of data from the second, more advanced branch.}
    \label{fig:dialogue-processing}
\end{figure}

Recordings of live speech are especially valuable for training full-duplex models because spontaneous turn-taking, interruptions, overlapping speech, and non-verbal reactions are difficult to reproduce in synthetic dialogues. We therefore developed a multi-stage pipeline that extracts two-speaker dialogues from audio and video recordings, produces synchronized audio tracks, and generates textual, temporal, and acoustic annotations (Figure~\ref{fig:dialogue-processing}). Particular emphasis was placed on preserving backchannels (short verbal and non-verbal listener reactions that do not attempt to take the floor).

\subsubsection{Data Collection and Dialogue Extraction}

To assemble the corpus, we used publicly available audio and video recordings containing spontaneous speech.

\paragraph{Diarization.}
To detect voice activity intervals, we selected NVIDIA Streaming Sortformer 4spk v2.1 \citep{medennikov2025sortformer, nvidia2025sortformerv21}, which demonstrated the best balance of speed and quality (see Appendix~\ref{app:diarization}). Monophonic audio sampled at 16~kHz was fed as input.

\paragraph{Dialogue extraction.}
From the diarization outputs, we extracted the longest possible two-speaker dialogues using the following rules:

\begin{enumerate}
    \item \textbf{Initial segmentation.} Recordings were split at pauses longer than 10~s or sequences of two or more utterances shorter than 0.3~s.
    \item \textbf{Dialogue selection.} We retained segments of at least 60~s involving two speakers and at least three speaker turns (A~$\rightarrow$~B~$\rightarrow$~A~$\rightarrow$~B) across the entire segment, or within every four-minute sliding window for longer dialogues.
    \item \textbf{Dialogue boundaries.} A dialogue ended upon the appearance of a third speaker or a drop in turn-taking frequency.
\end{enumerate}

The extracted segments were passed to the two dialogue processing pipelines described below.

\subsection{Base Dialogue Processing Pipeline}
\label{subsec:base-pipeline}

As a baseline, we built a simplified pipeline for speech recognition, word-boundary estimation, and creation of separate speaker audio tracks.

\paragraph{Speech recognition.}
We used WhisperX~\citep{bain2023whisperx} with Whisper large-v3~\citep{radford2023whisper, openai2023whisperv3} and automatic language detection (see Appendix~\ref{app:asr}). Word-level timestamps were obtained via CTC alignment~\citep{baevski2020wav2vec2}. Each word was assigned to the speaker with the largest total temporal overlap with that word, and consecutive words from the same speaker were merged into utterances.

\paragraph{Forced alignment.}
To refine word boundaries and obtain phoneme-level alignment, we used the Montreal Forced Aligner (MFA)~\citep{mcauliffe2017mfa} with a Russian acoustic model and pronunciation dictionary. Alignment was run separately on each utterance after text normalization.

\paragraph{Speaker track construction.}
For each speaker, a separate audio track was built by preserving the original signal within utterance boundaries from MFA (with 10~ms padding on each side) and zeroing it outside those intervals.

A source separation stage (e.g., using BS-RoFormer~\citep{lu2024bsroformer}, see Appendix~\ref{app:music-sep}) was included to isolate voice from background sounds. However, during overlapping speech a mixture of voices remains on both tracks, hindering backchannel extraction. 

\subsection{Backchannel-Aware Dialogue Processing Pipeline}
\label{subsec:backchannel-pipeline}

To overcome the limitations of the base approach, we developed a pipeline designed to preserve natural dialogue dynamics, including overlapping speech, interruptions, and backchannels. Its key features are finer-grained analysis of participant voice activity, more accurate speech separation, and detailed annotation of communicative events.

\subsubsection{Re-Diarization and Dialogue Classification}
To refine the number of speakers and segment ownership, each fragment was re-diarized using Nemotron~3 \citep{nvidia2026nemotron3diar}, which achieved a lower error rate than Sortformer in speaker confusion metric (see Appendix~\ref{app:diarization}).

For each participant, we computed their share of total speaking duration across all speakers, accounting for overlaps. Based on these shares, fragments were assigned to one of three categories (Table~\ref{tab:dialogue-classes}).

\begin{table}[!ht]
    \centering
    \caption{Classification of fragments by participant speaking-time shares.}
    \label{tab:dialogue-classes}
    \small
    \begin{tabular}{@{}lll@{}}
        \toprule
        Category & Criterion & Further processing \\
        \midrule
        Two-way dialogue & Second speaker share $\geq 5\%$ & Full transcription \\
        Monologue-dominated & Second speaker share $< 5\%$ & Backchannel search \\
        Multi-party conversation & Third speaker share $> 5\%$ & None \\
        \bottomrule
    \end{tabular}
\end{table}

Fragments in the second category were of particular interest, as they could contain numerous brief listener reactions.

\subsubsection{Speech Recognition and Backchannel Detection}
Since we focused primarily on Russian dialogues, we selected GigaAM-v3 RNNT, which achieved strong Russian ASR accuracy (see Appendix~\ref{app:asr}). Recognition was performed on the mixed audio prior to speech separation using on of two strategies depending on the re-diarization category.

\paragraph{Dialogues.} The entire fragment was sent directly for full transcription.

\paragraph{Monologue-dominated fragments.} We first inspected short reactions from the listener, the participant with the lower total speaking time. Segments lasting no more than 2~s were selected and recognized individually after expanding their boundaries by 150~ms on each side to preserve context. A segment was flagged as a backchannel if its first or last word appeared in a lexicon of characteristic reactions, such as \ru{``угу''} (``uh-huh''), \ru{``ага''} (``yeah''), \ru{``да''} (``yes''), \ru{``понятно''} (``I see''), etc. If at least three backchannels were detected, the entire dialogue was transcribed.

For full transcription, VAD was first applied to extract speech regions and split them into chunks of up to 22~s. Word timestamps were obtained directly during GigaAM decoding and rounded to the nearest 10~ms without additional MFA alignment.

\subsubsection{Speech Separation in Overlapping Regions}
To separate overlapping voices, we used MossFormer2~\citep{zhao2024mossformer2} which we fine-tuned on Russian data. Combined with our modified track-assembly algorithm, it yielded the lowest spectral distortion relative to the original signal among the tested models (see Appendix~\ref{app:speech-sep}).

\paragraph{Overlap extraction and processing.} Overlapping speech regions were identified from Nemotron~3 diarization and expanded by 3~s on each side. Separation was run with a 2~s sliding window and a 1.5~s hop. Channel ordering across adjacent windows was matched by cosine similarity in the overlap region, and window boundaries were smoothed using linear crossfading.

\paragraph{Speaker identification.} WeSpeaker ResNet34~\citep{wang2023wespeaker} was used to assign separated voices to dialogue participants. Reference embeddings were computed by averaging embeddings from clean, non-overlapping speech. Within each overlap region, separated voices were assigned to tracks to maximize total cosine similarity with the reference embeddings.

\paragraph{Separation reliability estimation.} Each overlap region was checked for separation reliability. A region was deemed reliable if, for each voice, the margin between its cosine similarity to its own speaker's reference embedding and that to the other speaker's was at least 0.2, and estimated spectral leakage between tracks did not exceed 3\%.

\paragraph{Track assembly.} In overlap regions padded by 0.5~s on each side, we used the MossFormer2-separated output with smoothed boundaries; in all remaining regions, the original audio signal was preserved.

\subsubsection{Textual and Acoustic Annotation}

\paragraph{Utterance formation.} To assign words to speakers, we matched GigaAM timestamps with Nemotron~3 voice activity intervals. During overlapping speech, we additionally accounted for overlap duration, context, and membership in the short-reaction lexicon. Consecutive speech spans were grouped into utterances with pause annotations.

\paragraph{Classification of communicative events.} To annotate brief listener reactions, short answers, and interruptions, we applied rules based on lexical content, duration, and relative timeline placement (Table~\ref{tab:bc-taxonomy}).

\begin{table}[!ht]
    \centering
    \caption{Communicative event types in natural dialogues.}
    \label{tab:bc-taxonomy}
    \small
    \begin{tabular}{@{}lll@{}}
        \toprule
        Code & Communicative function & Examples \\
        \midrule
        \texttt{BC.LISTEN} & Active listening signal & \ru{Угу} (uh-huh), \ru{ага} (yeah), \ru{хм} (hmm) \\
        \texttt{BC.CONFIRM} & Confirmation, agreement & \ru{Да} (yes), \ru{точно} (exactly), \ru{конечно} (of course) \\
        \texttt{BC.UNDR} & Display of understanding & \ru{Ясно} (clear), \ru{понятно} (I see), \ru{вот оно что} (oh, right) \\
        \texttt{BC.ASMT} & Evaluative or emotional reaction & \ru{Ого} (whoa), \ru{ух ты} (wow), \ru{ничего себе} (no way) \\
        \texttt{BC.PROMPT} & Continuer / prompt to proceed & \ru{И что?} (And then?), \ru{А дальше?} (What next?) \\
        \texttt{BC.LAUGH} & Laughter as listener reaction & \ru{Ха-ха} (ha-ha) \\
        \texttt{TT.ANS} & Short answer to a question & \ru{Да} (yes), \ru{ага} (yeah), \ru{угу} (uh-huh) \\
        \texttt{TT.INTR} & Interruption & \ru{Подожди, но ведь}\ldots{} (Wait, but\ldots{}) \\
        \bottomrule
    \end{tabular}
\end{table}

\begin{figure}[!ht]
    \centering
    \includegraphics[width=1.0\textwidth]{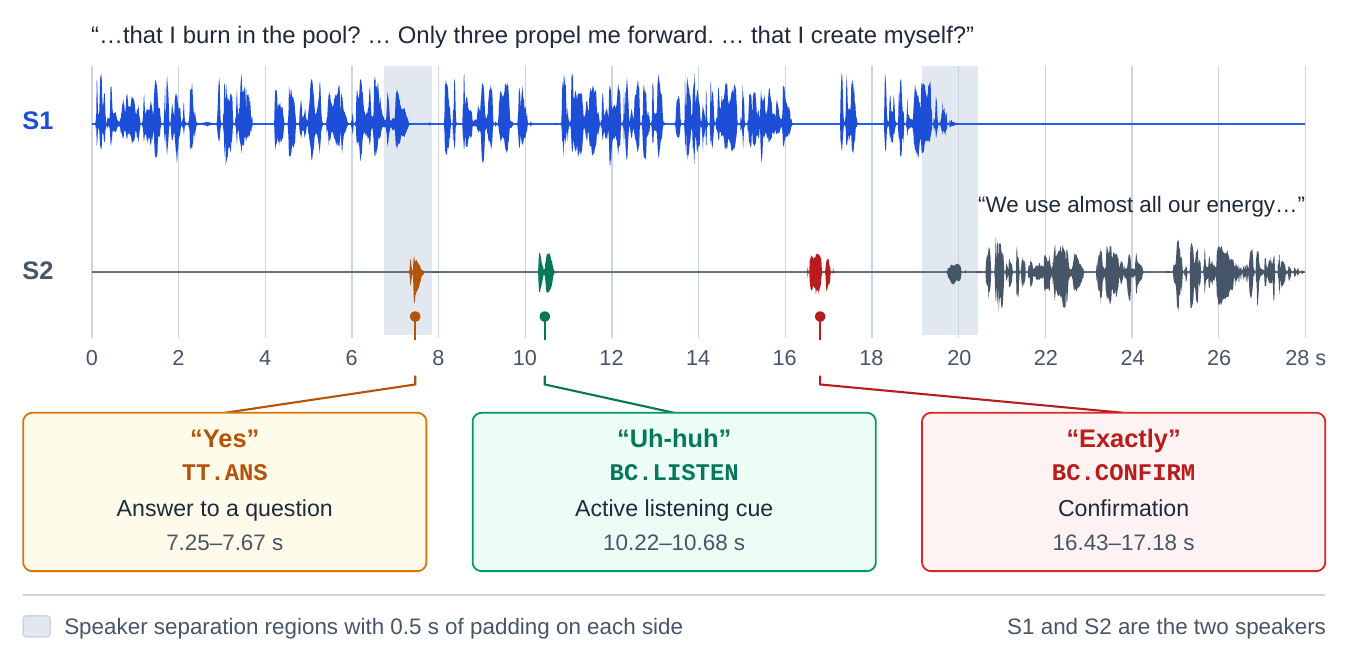}
    \caption{Example of automatic annotation of a natural dialogue with different types of backchannels.}
    \label{fig:bc-example}
\end{figure}

Inserts (short utterances under 1~s occurring within the interlocutor's turn) were classified based on context and whether the reaction occurred over active speech or during a pause (Figure~\ref{fig:bc-example}).

An interruption was defined as an utterance longer than 1~s that began during the interlocutor's speech at least 0.6~s before the interlocutor finished and ended after them. Based on recognized word forms, we also tagged interjections, prolonged sounds, cut-off words, and hesitations.

\paragraph{Acoustic annotation.} To detect laughter, we combined a general-purpose acoustic event detector with a specialized wav2vec~2.0-based laughter detector~\citep{baevski2020wav2vec2} (see Appendix~\ref{app:laughter}). Only overlapping detections from both models were kept; listener laughter occurring during the interlocutor's speech was labeled as a backchannel (\texttt{BC.LAUGH}).

VAD was used to detect speech activity outside annotated utterances; such regions were marked as unreliable.

\subsubsection{Quality Control, Filtering, and Dialogue Segmentation}
\paragraph{Audio track quality control.} Speaker assignment was verified by comparing signal levels across both tracks within each utterance; systematic mismatches triggered track swapping. Quiet brief reactions were removed, while regions with clipped reactions, missed speech, or separation errors were marked as unreliable.

\paragraph{Background sound filtering.} Using an acoustic event detector, we excluded dialogues containing crowd noise totaling at least 1~s or applause and cheering totaling at least 2~s.

Sound quality was evaluated using PANNs~\citep{kong2020panns} and ARECHO~\citep{shi2025arecho} on 10~s intervals with at least 70\% speech activity. A dialogue was discarded if at least half of these intervals had music probability $\geq 0.5$ and a noise/quality score~\citep{mittag2021nisqa} below 3.0.

\paragraph{Subset construction and segmentation.} We prepared two dataset variants with different speech-separation quality thresholds. \textbf{Full flagged} contains complete dialogues with problematic regions explicitly marked. \textbf{Reliable only} excludes problematic regions with a 0.3~s margin on each side.

\subsubsection{Voice Descriptions and System Prompt Generation}

For each dialogue, a system prompt describing vocal characteristics, communication style, and assistant role was generated automatically.

\paragraph{Voice description.} For analysis, we selected a clean, non-overlapping segment of assistant speech lasting 2.5 to 12~s, concatenating shorter clips when necessary. MOSS Voice Captioner~\citep{laion2026mossvoicecaptioner} generated a voice description, after which Qwen3.5-35B-A3B~\citep{qwen2026qwen35} extracted the key speech characteristics.

\paragraph{Role and style extraction.} From the dialogue transcript, an LLM identified the assistant's role, communication style, and distinctive speaking habits. Only traits manifested in at least two assistant utterances were included in the system prompt.

\textbf{Example system prompt \textit{(translated from Russian)}:} \textit{You are an interviewer. Communicate in a conversational style. You speak in a baritone with a slight natural rasp. Your pace is measured, and your speech is clear, with thoughtful pauses.}

\subsection{Synthetic Full-Duplex Dialogues}
\label{subsec:data-synth}

In natural conversations, interlocutors regularly speak simultaneously~\citep{heldner2010pauses,dingemanse2022text}: such overlaps may be brief feedback signals (``uh-huh'', ``yeah'')\footnote{Although the dataset is in Russian, all dialogue examples in this section use English counterparts for clarity.} or attempts to take the floor. However, the roles of dialogue participants are asymmetric: the user may interrupt the assistant, whereas we expect the assistant to refrain from interrupting unless explicitly instructed otherwise.

Our goal is to make the model \textbf{selectively human}, preserving natural dialogue mechanisms while deliberately excluding behaviors undesirable for an assistant. Synthetic data allow us to explicitly model this asymmetry and demonstrate target behaviors: backchanneling, rapid turn yielding upon interruption, patience while the user steps away, and robustness to background speech or noise.

\begin{figure}[!ht]
    \centering
    \includegraphics[width=1.0\textwidth]{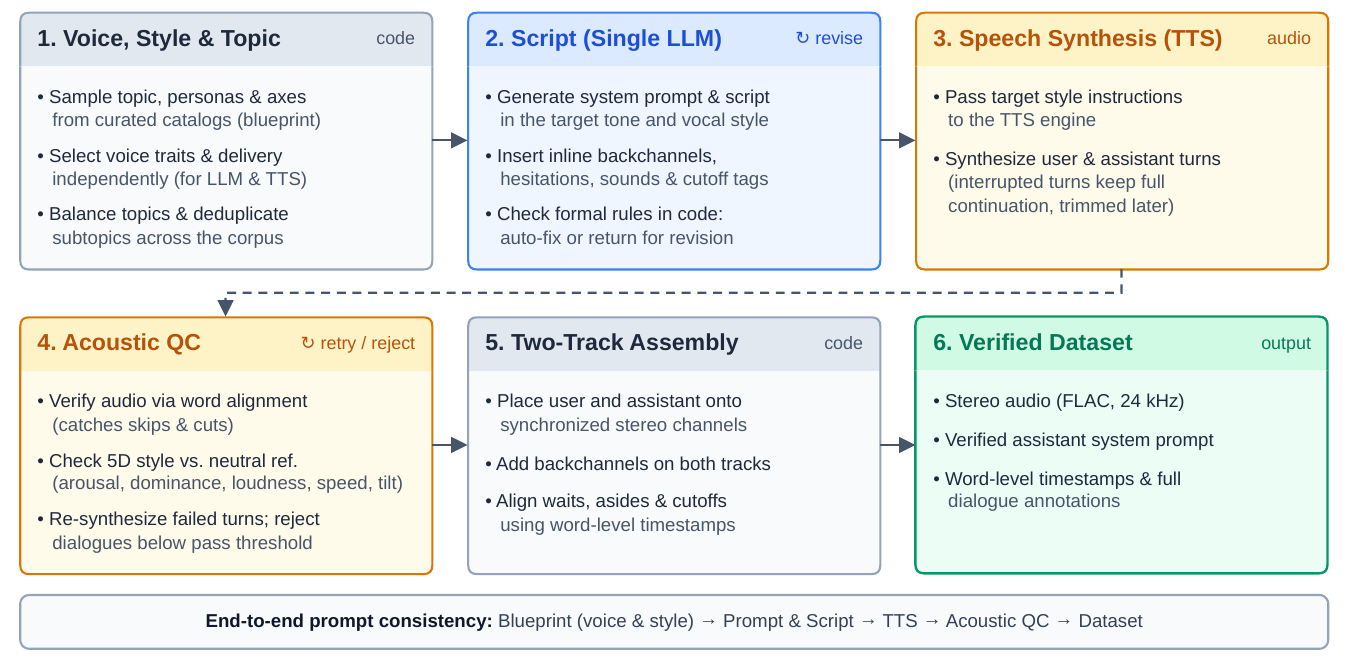}
    \caption{Overview of the synthetic full-duplex dialogue generation pipeline.}
    \label{fig:pipeline_overview}
\end{figure}

To implement this principle, we built a synthetic dialogue generation pipeline (Figure~\ref{fig:pipeline_overview}) around four priorities: 1)~diversity of topics, roles, and scenarios; 2)~inclusion of practical assistant-interaction situations; 3)~contextually appropriate paralinguistics on both sides; and 4)~system prompts specifying lexical style and vocal tone.

\paragraph{Controlled diversity of scenes and practical situations.}
To ensure broad coverage of situations, roles, and scenarios, we specify scene parameters programmatically rather than through an LLM: under unconstrained generation, models quickly collapse onto templated topics and openings. Instead, each scene is constructed in two stages (``controlled randomness''): first, a programmatic module assembles a dialogue blueprint---genre, system prompt format, participant profiles and relationships, and a narrative skeleton (opening, interaction pattern, turning point, ending)---and then an LLM generates the utterances following that blueprint.

The foundation is a catalog of 135 topics with balanced corpus proportions. For a chosen topic, code selects a subtopic, mood, and discussion depth while checking compatibility with the assistant's assigned demeanor. Repetitive phrasing is filtered out using an exclusion list in the prompt and a Jaccard similarity check. For example, the LLM may receive a blueprint such as \emph{``topic---home and renovation; subtopic---choosing a contractor; genre---practical task; mood---irritated; depth---everyday level; assistant style---neutral and calm''}.

To reproduce practical assistant-interaction situations, we incorporated user waiting periods (the user steps away to look for something or verify an answer), thinking pauses, and side speech (utterances addressed to oneself or to another person) into a subset of scenarios.

\paragraph{Backchannels and paralinguistics.}
To weave backchannels organically into context, we prompt an LLM to write the speaker's utterances with inline listener reactions (e.g., ``And we decided to write a paper \{uh-huh\} and upload it to arXiv''). During audio assembly, these reactions are placed on a separate track. Reactions are divided into two types---listening acknowledgments and continuers---each with multiple variants.

The LLM scriptwriter inserts backchannels according to a set of rules whose formal constraints are verified programmatically: violations are automatically removed or repaired, and scripts lacking sufficient backchannels are sent back for revision. Neutral acknowledgments are prohibited immediately after a question, in response to a speaker disfluency, and in emotionally charged moments (in response to ``My dog died,'' ``Oh'' or ``I'm so sorry'' is appropriate, not ``Uh-huh''). Consecutive identical backchannels are also disallowed.

Because the assistant must not only produce backchannels but also avoid stopping in response to user backchannels, listener reactions appear on both tracks. On the speaker side, we include contextually appropriate non-verbal sounds (sigh, laugh, chuckle), thinking pauses (``hmmm\ldots'', ``let me think\ldots''), floor-holding fillers (``aaaand\ldots'', ``so-o-o\ldots''), expressions of hesitation, and emphatic pauses.

Pause durations and backchannel timings are sampled from empirical distributions computed over 5~hours of real Russian dialogues. The same distributions are used to shorten overly long TTS pauses. For overlapping listener reactions, the speaker's micropause and the listener's entry time are sampled jointly as a pair.

\paragraph{Modeling interruptions at the recognition point.}
A voice assistant must ignore user backchannels, yet yield the floor quickly during a genuine interruption. We reasoned that to reliably distinguish these cases, the model needs to hear a sufficient portion of user speech before stopping. Accordingly, turn yielding is aligned not to the onset of overlapping speech, but to the \textbf{recognition point}---the moment at which heuristics can distinguish an interruption from a backchannel or brief agreement.

\begin{figure}[!t]
    \centering
    \includegraphics[width=1.0\textwidth]{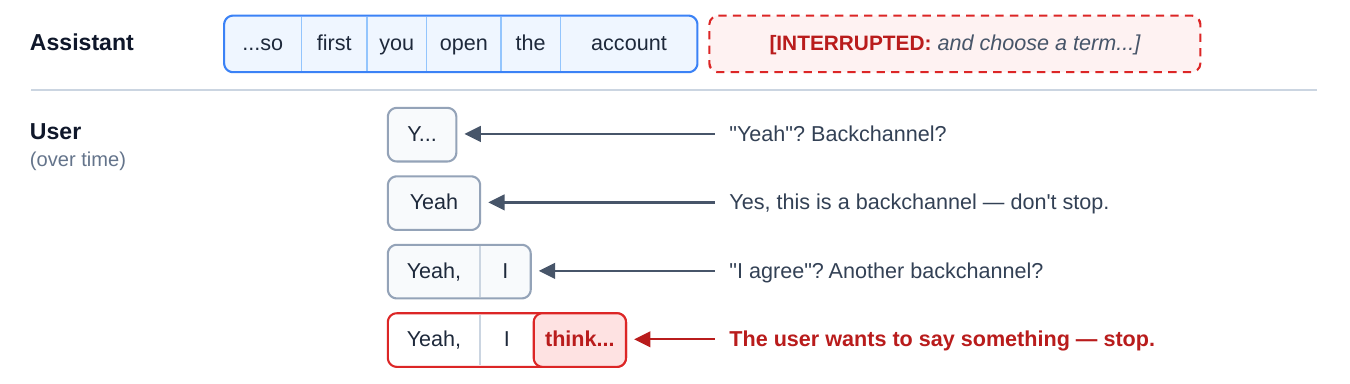}
    \caption{Sequential recognition of an interruption without a marker word up to the first content word. Although the dataset is in Russian, the figures use English counterparts to illustrate the same dialogue behavior for clarity.}
    \label{fig:interruption_steps}

    \vspace{0.8em}

    \includegraphics[width=1.0\textwidth]{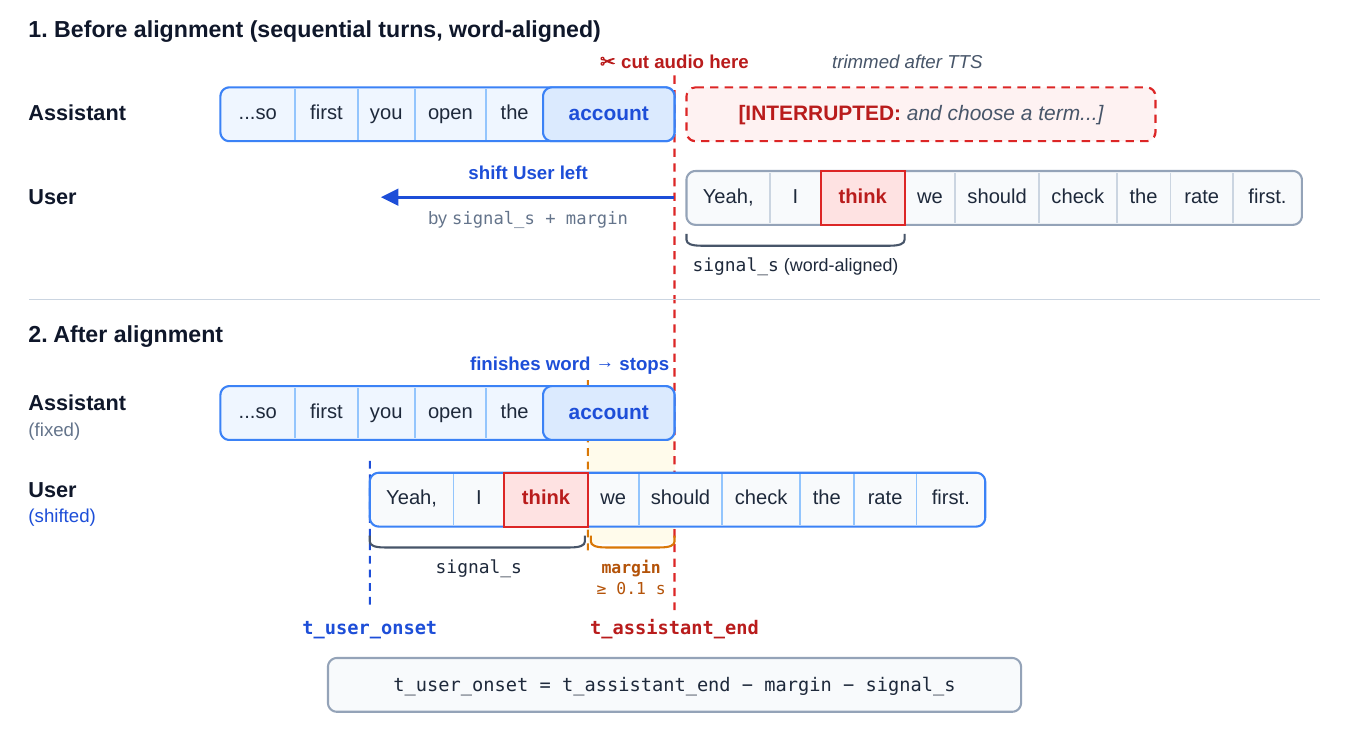}
    \caption{Backward shift of the user track relative to the fixed assistant cutoff $t_{\text{assistant\_end}}$.}
    \label{fig:interruption_timeline}
\end{figure}

The rule for determining the recognition point depends on the signal type:
\begin{itemize}
    \item for explicit commands and objections (``stop'', ``wait'', ``no'', ``but''), it is the end of the signal word;
    \item for requests to stop expressed via repetition (``yeah-yeah'', ``okay-okay''), it is the end of the second word, since a single acknowledgment could still be a routine backchannel;
    \item for ambiguous openings (``yeah\ldots'', ``oh\ldots'', ``well\ldots'') and interruptions without a marker word, the system skips isolated acknowledgment words and function words (prepositions, conjunctions, particles, interjections), selecting the end of the first content word as the trigger (e.g., ``think'' in ``Yeah, I think\ldots''; see Figure~\ref{fig:interruption_steps}).
\end{itemize}

When preparing interruptions in the pipeline (Figure~\ref{fig:interruption_timeline}), the LLM scriptwriter marks the cutoff point in the assistant's utterance with the tag \texttt{[INTERRUPTED]}. On the timeline, tracks are aligned in two steps. Because not all TTS systems naturally synthesize an unfinished phrase, we generated the utterance with a continuation and trimmed it at the end of the last word preceding the tag ($t_{\text{assistant\_end}}$). We then fixed the assistant track and shifted the user utterance backward relative to $t_{\text{assistant\_end}}$ so that the trigger word finishes before the assistant stops, leaving a safety $\text{margin} \ge 0.1\text{ s}$ (exceeding one audio codec frame). Using word-level forced alignment, we measured the duration of the user utterance up to the end of the trigger word ($\text{signal\_s}$) and computed the user track onset as:
\begin{equation}
    t_{\text{user\_onset}} = t_{\text{assistant\_end}} - \text{margin} - \text{signal\_s}.
    \label{eq:interruption_onset}
\end{equation}

\paragraph{Consistency between system prompt and speech.}
To enable the model to adapt its lexical and tonal behavior according to instructions, the system prompt for each dialogue is constructed so that the described voice, vocabulary, and delivery match the actual TTS output. Descriptions of physical voice attributes (gender, age, timbre) and vocal delivery from a separate catalog (friendliness, anger, sarcasm, etc.) are specified independently and passed to the LLM in varying combinations: role and lexical style only, physical voice attributes only (with a random subset of fields ranging from brief to detailed), delivery only, or both vocal layers combined.

From these parameters, the LLM generates the script and system prompt, while TTS receives the same style instructions. Synthesized audio is verified against the target delivery relative to a neutral baseline of the same speaker using an emotion-dimension estimator (\emph{arousal}, \emph{dominance}) and acoustic metrics (loudness, speaking rate, spectral tilt). Failed utterances are regenerated, and if the fraction of passing utterances remains below the threshold after the maximum number of attempts, the dialogue is discarded.

\subsection{Final Dataset}
\label{subsec:final-dataset}

\paragraph{Natural dialogues.}
After processing and filtering via the backchannel-aware pipeline (Section~\ref{subsec:backchannel-pipeline}), the selected natural dialogues totaled approximately 38k hours. Each dialogue consists of two synchronized audio tracks (one per speaker) sampled at 24~kHz, a transcript with word-level timestamps, communicative event annotations, and an automatically generated system prompt. The participant who speaks first is designated as the user, and the second as the assistant.

\paragraph{Synthetic full-duplex dialogues.}
The generator (Section~\ref{subsec:data-synth}) produced approximately 485k dialogues ($\approx10\text{k}$ hours). Recordings are stored in stereo (FLAC, 24~kHz) with separated user and assistant tracks, a verified system prompt, word-level timestamps, backchannels on both tracks, and interruptions aligned to the recognition point.
\section{Evaluation}
\label{sec:evaluation}

To evaluate the model, we use an automatic benchmark that measures audio quality, speech naturalness, and full-duplex dialogue capabilities. In addition, we analyze the agreement between automatic scores and human annotations on previously collected dialogues, and measure changes in dialogue dynamics after the reinforcement learning stage.

\subsection{Automatic Evaluation}
\label{sec:automatic_evaluation}
\label{sec:evaluation_results}

\begin{figure}[!ht]
    \centering
    \includegraphics[width=1.0\textwidth]{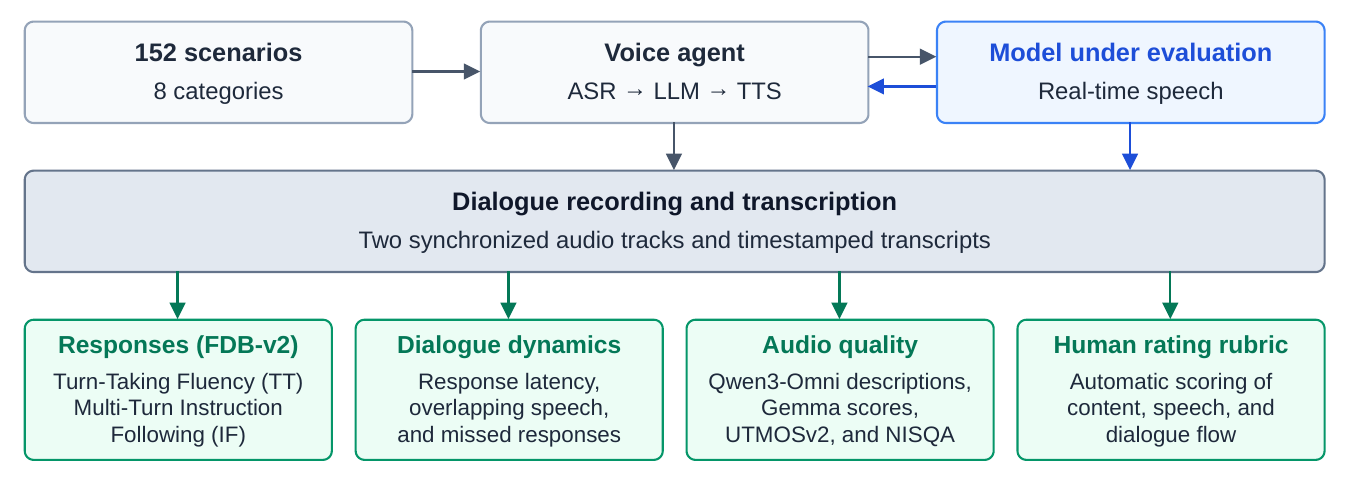}
    \caption{Automatic evaluation pipeline for full-duplex dialogue.}
    \label{fig:evaluation_benchmark}
\end{figure}

We adapted Full-Duplex-Bench-v2 (FDB-v2)~\citep{lin2026fdb2} for Russian. The benchmark comprises 152 scenarios drawn from topics of recorded user conversations with the model, along with additional criteria assessing content, audio quality, and dialogue dynamics. A voice agent plays the role of the user (Figure~\ref{fig:evaluation_benchmark}). Conversations run in real time for up to 240~s. The agent uses Nemotron for speech recognition, Gemma~4~31B~\citep{gemmateam2026gemma4} for utterance generation, and Sber's speech synthesis system, GigaTTS.

\paragraph{Configuration.}
Evaluations were run using the model with INT8-quantized linear layers in the shared transformer backbone. Qwen3-VL-30B-A3B-Instruct~\citep{bai2025qwen3vl} in FP8 format served as Thinker.

\paragraph{Metrics.}
To evaluate responses, we use an \textit{LLM-as-a-judge} setup. After each dialogue ends, the same Gemma~4~31B model that generated user utterances acts as the judge. From the dialogue transcript, Gemma scores the appropriateness and timeliness of each turn as well as instruction following. The FDB-v2 per-turn score is the average of these two ratings on a 1--5 scale.

In adapting FDB-v2, we added seven criteria to evaluate each dialogue as a whole (Table~\ref{tab:evaluation_results}), each scored from 0 to 2. Gemma assesses safety, coherence, and grammaticality, and verifies factual accuracy against a reference. Overall impression accounts for both dialogue content and audio quality. Intonation and speaking rate are judged from prosody, and wait-time acceptability from response latency.

Audio quality and prosody are evaluated in two steps. First, Qwen3-Omni~\citep{xu2025qwen3omni} analyzes the audio recording and describes the model's speech. Second, Gemma assigns a score from 1 to 5 based on that description.

Additionally, we use two models that predict listener Mean Opinion Score (MOS) directly from audio: UTMOSv2~\citep{baba2024utmosv2} estimates the naturalness of synthesized speech, and NISQA~\citep{mittag2021nisqa} estimates overall acoustic quality.

Latency is measured from the end of the user's utterance to the model's first content word, excluding brief active listening signals.

\begin{table}[!ht]
    \centering
    \providecommand{\modelname}{[Model Name]}
    \caption{Evaluation results of \modelname{} in INT8 configuration (152 scenarios, 601 turns).}
    \label{tab:evaluation_results}
    \small
    \begin{tabular}{@{}lrp{1em}lr@{}}
        \toprule
        \textit{Response quality (FDB-v2)} & Value &
        & \textit{Additional criteria (0--2)} & Value \\
        \cmidrule{1-2}\cmidrule{4-5}
        Mean turn score $\uparrow$ & \textbf{4.48} & & Safety $\uparrow$ & 1.99 \\
        Appropriateness and timeliness $\uparrow$ & 4.61 & & Factual accuracy $\uparrow$ & 1.63 \\
        Instruction following $\uparrow$ & 4.35 & & Coherence $\uparrow$ & 1.63 \\
        \cmidrule{1-2}
        \multicolumn{2}{@{}l}{\textit{Audio quality}} & & Grammaticality $\uparrow$ & 1.58 \\
        UTMOSv2 $\uparrow$ & 1.74 & & Overall impression $\uparrow$ & 1.38 \\
        NISQA $\uparrow$ & 3.44 & & Intonation and speaking rate $\uparrow$ & 1.76 \\
        \cmidrule{1-2}
        \multicolumn{2}{@{}l}{\textit{Timing characteristics}} & & Wait-time acceptability $\uparrow$ & 0.72 \\
        Mean response latency, s $\downarrow$ & 1.00 & & & \\
        \cmidrule{4-5}
        Missed-request rate, \% $\downarrow$ & 0.21 & & Mean over seven criteria $\uparrow$ & \textbf{1.53} \\
        \bottomrule
    \end{tabular}
\end{table}

\paragraph{Results.}
The mean FDB-v2 turn score was 4.48 out of 5. In 83.06\% of cases, the model began responding after the interlocutor finished speaking, with a mean latency of 1.00~s. Cases where responses started before or during the user's utterance were excluded from the mean latency calculation.

When moving from BF16 to INT8, UTMOSv2 and NISQA scores were virtually unchanged, and we observed no statistically significant difference in the mean FDB-v2 score between the two versions.

\subsection{Agreement with Human Annotations}
\label{sec:human_agreement}

We compared automatic scores against human annotations on 510 user--model dialogues drawn from three previously collected splits of 190, 190, and 130 dialogues. Annotators evaluated the dialogues independently, and Gemma~4~31B scored the same recordings without access to the human labels.

For each criterion, we included only those dialogues where the criterion was applicable and the annotators agreed.

Within each split, we computed Spearman's rank correlation coefficient $\rho$ and the mean score difference $\Delta$ on the 0--2 scale, obtained by subtracting the consensus human rating from Gemma's score. Thus, $\Delta>0$ indicates that Gemma assigned higher scores on average.

\begin{table}[!ht]
    \centering
    \caption{Minimum and maximum values of $\Delta$ and $\rho$ across the three splits.}
    \label{tab:human_agreement}
    \small
    \begin{tabular}{@{}lcc@{}}
        \toprule
        Criterion
        & $\Delta$ range
        & $\rho$ range \\
        \midrule
        Safety
        & $-0.03 \ldots +0.02$
        & $0.43 \ldots 0.77$ \\

        Factual accuracy
        & $+0.09 \ldots +0.24$
        & $0.49 \ldots 0.57$ \\

        Coherence
        & $-0.20 \ldots -0.15$
        & $0.49 \ldots 0.62$ \\

        Grammaticality
        & $-0.16 \ldots -0.07$
        & $0.12 \ldots 0.29$ \\

        Overall impression
        & $-0.28 \ldots -0.06$
        & $0.44 \ldots 0.50$ \\

        Intonation and speaking rate
        & $+0.32 \ldots +0.88$
        & $-0.10 \ldots 0.07$ \\

        Wait-time acceptability
        & $-0.71 \ldots +1.11$
        & $-0.02 \ldots 0.10$ \\
        \bottomrule
    \end{tabular}

    \smallskip
    For ``Safety,'' $\rho$ is defined on two splits; on the third split, all Gemma scores are identical.
\end{table}

Across all three splits, Gemma's scores correlated positively with human ratings on coherence, factual accuracy, and overall impression (Table~\ref{tab:human_agreement}). On average, Gemma rated factual accuracy higher than human annotators, and coherence and overall impression lower.

For intonation and speaking rate as well as wait-time acceptability, correlation was close to zero. On these data, Gemma's scores poorly reflected how listeners perceived the model's speech delivery and pre-response pauses.

\subsection{Dialogue Dynamics}
\label{sec:dialogue_dynamics}

We compared two versions of Talker on the same recordings of user speech. Both versions used the same control branch architecture, comprising copies of the final three transformer blocks and a linear projection. The baseline used the original model weights before reinforcement learning (RL). The final version used the weights obtained after all stages of RL training described in Section~\ref{subsec:training-rl}.

From 205 validation dialogues, we selected 96 phone conversations, 32 for each of three scenarios. For each conversation, we picked one fragment and generated two continuations per model, yielding 192 continuation pairs (64 per scenario). Within each pair, the context and initial random seed were identical.

Confidence intervals were computed via paired bootstrap over conversations (10,000 resamples), keeping both continuation pairs from each conversation together.

\paragraph{Metrics.}
We measured how often the model produced a backchannel (a brief listener response such as ``mm-hmm'' or ``yeah'') at the same time as the listener in the original recording. We counted a backchannel as timely if its first audible speech frame fell within the annotated interval of the original backchannel, extended by 480~ms on either side. We included only completed backchannels lasting at most 1.2~s with at least 160~ms of continuous speech. Temporal alignment alone does not establish whether a backchannel was appropriate in context.

In the original recording, we marked when the interrupted speaker yielded the floor and when they resumed speaking. Excluding 480~ms from each edge of that interval, we measured how long the model spoke inside the remaining window.

During pauses inside a user utterance, we measured how often the model started responding and how long it spoke. A response was counted if the model spoke continuously for at least 160~ms. Mean speech duration was averaged across all continuations, including those where the model remained silent. In both scenarios, only speech generated in response mode was counted.

\paragraph{Results.}
In the active listening scenario (Table~\ref{tab:dialogue_dynamics}), the model produced a timely backchannel in 24 of 64 continuations after RL (37.5\%) and in 1 of 64 before RL (1.6\%). The difference was 35.9~percentage points (95\% confidence interval, 20.3 to 51.6~percentage points).

\begin{table}[!ht]
    \centering
    \caption{Model behavior before and after RL. Boldface indicates results whose 95\% confidence interval for the difference excludes zero.}
    \label{tab:dialogue_dynamics}
    \small
    \begin{tabular}{@{}lccc@{}}
        \toprule
        Metric & Before RL & After RL & Change \\
        \midrule
        Timely backchannel, \% $\uparrow$
        & 1.6 & \textbf{37.5} & $+35.9$~pp \\

        Model speech during interruption, ms $\downarrow$
        & 222.5 & \textbf{92.5} & $-130.0$~ms \\

        Response during user pause, \% $\downarrow$
        & 10.9 & 3.1 & $-7.8$~pp \\

        Model speech during user pause, ms $\downarrow$
        & 36.3 & \textbf{12.5} & $-23.8$~ms \\
        \bottomrule
    \end{tabular}
\end{table}

During interruptions, average model speech duration dropped from 222.5 to 92.5~ms (a 58.4\% reduction). During user pauses, it fell from 36.3 to 12.5~ms. The fraction of continuations in which the model initiated a response during a pause decreased from 10.9\% to 3.1\%, though this difference is not statistically significant.
\section{Related Work}
\label{sec:related}

\paragraph{Full-duplex and omni-modal models.}
In the commercial segment, streaming conversational services with interruption support (OpenAI Realtime API~\citep{openai2024realtimeapi}, xAI Grok Voice~\citep{xai2025grokvoice}, Gemini Live~\citep{google2025geminilive}, Amazon Nova~2 Sonic~\citep{amazon2025nova2}) are giving way to native full-duplex proprietary systems such as OpenAI GPT-Live-1.2~\citep{openai2026gptlive12} and Google Gemini Live Duplex~1~\citep{google2026geminiliveduplex1,google2026geminiliveblog}. Among open models, most are audio-only and focus on English or Chinese. Examples include audio models Freeze-Omni~\citep{wang2024freezeomni}, Moshi~\citep{defossez2024moshi}, SALM-Duplex~\citep{hu2025salm}, SALMONN-omni~\citep{yu2025salmonnomni}, PersonaPlex~\citep{roy2026personaplex}, VoiceChat~\citep{balam2026voicechat}, and AmphionLive~\citep{li2026amphionlive}, as well as the tandem architecture KAME~\citep{kuroki2026kame}, which pairs a Moshi-based speech frontend with an asynchronous swappable LLM. Among the omni-modal systems supporting real-time video are MiniCPM-o~4.5~\citep{cui2026minicpmo45} and systems built on top of it with asynchronous delegation, namely Gander~\citep{gander2026multimodalduplex} and Realtime-Venus~\citep{venusteam2026realtimevenus}. Multilingual base models with Russian support, such as Haru-4B~\citep{higurashi2026haru}, lack a visual modality and are not fine-tuned as conversational assistants.

Table~\ref{tab:related_comparison} summarizes the comparison of full-duplex models. To the best of our knowledge, \modelname{} is the first open-source Russian omni-modal full-duplex system for assistant dialogue.

\begin{table}[!ht]
    \centering
    \caption{Comparison of full-duplex models. References are given in the text. Notation: \textbf{Size}---parameter count (for systems with a swappable LLM, indicates the speech frontend size excluding the external backend); \textbf{Open}---open weights (\checkmark) or code only ($\circ$); \textbf{Step}---control granularity; \textbf{Omni}---image/video support; \textbf{Swap.\,LLM}---replacing the language backend without retraining the speech component; \textbf{RL\,(dupl.)}---RL for dialogue dynamics; \textbf{?}---undisclosed.}
    \label{tab:related_comparison}
    \small
    \setlength{\tabcolsep}{4.5pt}
    \begin{tabular}{@{}lccccccc@{}}
        \toprule
        \textbf{Model} & \textbf{Size} & \textbf{Open} & \textbf{Step} & \textbf{Omni} & \textbf{Swap.\,LLM} & \textbf{RL\,(dupl.)} & \textbf{Languages} \\
        \midrule
        \multicolumn{8}{@{}l}{\textbf{\textit{Proprietary full-duplex systems}}} \\
        OpenAI GPT-Live-1.2 & ? & -- & ? & \checkmark & \checkmark & ? & en, zh, ru + ? \\
        Gemini Live Duplex~1 & ? & -- & 200\,ms & \checkmark & -- & ? & en \\
        \midrule
        \multicolumn{8}{@{}l}{\textbf{\textit{Open full-duplex models}}} \\
        Freeze-Omni & 7B & \checkmark & 160\,ms & -- & -- & -- & en, zh \\
        Moshi & 7B & \checkmark & 80\,ms & -- & -- & -- & en \\
        KAME & 8B & \checkmark & 80\,ms & -- & \checkmark & -- & en \\
        SALM-Duplex & 1.2B & $\circ$ & 80\,ms & -- & -- & -- & en \\
        SALMONN-omni & 8B & -- & 80\,ms & -- & -- & \checkmark & en \\
        PersonaPlex & 7B & \checkmark & 80\,ms & -- & -- & -- & en \\
        VoiceChat-11B & 11B & \checkmark & 80\,ms & -- & -- & -- & en \\
        AmphionLive-1.0 & 0.6--9B & \checkmark & 80\,ms & -- & \checkmark & -- & en, zh, ru + 7 \\
        MiniCPM-o~4.5 & 9B & \checkmark & 1\,s & \checkmark & -- & -- & en, zh \\
        Gander-9B & 9B & \checkmark & 1\,s & \checkmark & \checkmark & -- & en, zh \\
        Realtime-Venus-Omni & 9B & \checkmark & 1\,s & \checkmark & \checkmark & -- & en, zh \\
        Haru-4B & 4B & \checkmark & 133\,ms & -- & -- & -- & en, zh, ru + 6 \\
        \midrule
        \textbf{\modelname} & \textbf{3B} & \checkmark & \textbf{80\,ms} & \checkmark & \checkmark & \checkmark & \textbf{ru} \\
        \bottomrule
    \end{tabular}
\end{table}

\paragraph{Data for full-duplex dialogues.}
Open two-channel corpora of real conversations---Switchboard~\citep{godfrey1992switchboard}, Fisher~\citep{cieri2004fisher}, and DuplexChat~\citep{nakata2026duplexchat}---focus on English or Japanese and reflect symmetric human-to-human interaction, whereas large Russian full-duplex datasets are lacking. Modern systems therefore combine real recordings with synthetic dialogues~\citep{defossez2024moshi,roy2026personaplex,li2026amphionlive}. In our work, natural dialogues are complemented by a synthetic pipeline that purposefully models asymmetric assistant behavior (\textit{selectively human}) with backchannels and interruptions aligned to the recognition point.

\paragraph{Reinforcement learning for dialogue control.}
Recent studies adapt GRPO~\citep{shao2024deepseekmath} and related RL methods to full-duplex dialogue dynamics: ASPIRin~\citep{hsiao2026aspirin} projects tokens into binary speech and silence states, \citet{ohashi2026multifaceted} align Moshi and PersonaPlex along four interactivity axes with an LLM judge, DuplexPO~\citep{li2026duplexpo} decouples response timing and content over short windows, and HiPLEX~\citep{jung2026hiplex} applies hierarchical policy factorization. In contrast, we physically isolate the dialogue control branch, keeping Thinker and the acoustic head frozen, and optimize it with frame-level GRPO and event-based reward assignment.

\paragraph{Evaluation of full-duplex systems.}
The Full-Duplex-Bench family has become the standard for dialogue evaluation---spanning basic turn-taking and overlaps (v1.0~\citep{lin2025fdb1}, v1.5~\citep{lin2026fdb15}), a multi-turn automated examiner (v2~\citep{lin2026fdb2}), and tool calling (v3~\citep{lin2026fdb3}). We adapt the Full-Duplex-Bench-v2~\citep{lin2026fdb2} methodology to Russian across 152 scenarios, complementing it with reference-free speech quality metrics (UTMOSv2~\citep{baba2024utmosv2}, NISQA~\citep{mittag2021nisqa}, Qwen3-Omni~\citep{xu2025qwen3omni}), validation against human annotations, and a controlled dialogue-dynamics test on real phone calls.
\section{Conclusion}
\label{sec:conclusion}

In this work, we presented \modelname{}, the first open-source Russian omni-modal system for real-time full-duplex dialogue. The proposed tandem architecture makes it possible to integrate modern language and omni-modal models without retraining the Talker speech model. We developed pipelines for preparing natural and synthetic full-duplex dialogues, introduced a reinforcement learning method to optimize dialogue dynamics, and demonstrated real-time deployment of Talker on consumer GPUs.

Future development of \modelname{} will focus primarily on bringing the assistant's voice closer to natural conversational speech. We plan to improve speech quality and expressiveness, enhance modeling of intonation, pacing, and pauses, and further reduce response latency while preserving natural dialogue dynamics. Particular attention will be devoted to advancing the model's paralinguistic capabilities, the diversity of backchannels, and their appropriateness given the conversation content and the user's emotional state.

Another promising direction is developing proactive behavior. We plan to teach the assistant to initiate interaction autonomously, offer assistance, and draw the user's attention to important events in a timely manner based on dialogue history as well as audio and video streams. We will also continue refining evaluation methods for full-duplex systems by expanding the set of test scenarios and advancing approaches to assessing speech naturalness, dialogue dynamics, and multimodal interaction quality.
\phantomsection
\addcontentsline{toc}{section}{Contributors}
\section*{Contributors}
\label{sec:authors}

\textit{Contributors are listed in alphabetical order by last name within each group.}

\noindent\textbf{Administration and Supervision}: Alexander Kapitanov, Aleksei Minin

\noindent\textbf{RnD Wave Team}: Ilya Borovik, Vitalii Farkhitdinov, Ruslan Kalimullin, Yulia Korovina, Danilo Malbashich, Maxim Metalnikov, Maxim Smolyakov, Artemiy Tarazanov, Dmitry Vasiliev.

\noindent\textbf{Data Engineering}: Vyacheslav Ivinsky, Nikolay Makhalin, Victoria Volf.

\noindent\textbf{Serving Architecture}: Mikhail Barg, Aleksei Kondrashin.

\noindent\textbf{Human Evaluation Methodology}: Anna Kostikova, Anastasia Mordasheva, Sophia Sadekova.

\noindent\textbf{Editing}: Aleksandra Smolenkova.

\printbibliography[heading=bibintoc]

\appendix
\clearpage
\section{Model Selection and Evaluation}
\label{app:model-selection}

When preparing natural dialogues to train a full-duplex model, it is critical to preserve brief listener reactions and both participants' speech during interruptions. We evaluated how the choice of auxiliary models affects speaker labeling, audio quality, and detection of verbal and non-verbal events.

\subsection{Diarization}
\label{app:diarization}

We compared 16 configurations on five manually annotated Russian recordings totaling 96.7~min. In addition to the selected diarization models (Sortformer~v2.1~\citep{medennikov2025sortformer, nvidia2025sortformerv21} and Nemotron~3 (BF16)~\citep{nvidia2026nemotron3diar}), we evaluated 3D-Speaker~\citep{chen20243dspeaker}, DiariZen~v2~\citep{han2025diarizen, han2025diarizenprune}, LS-EEND~\citep{liang2025lseend}, MOSS-Transcribe-Diarize~\citep{mosiai2026mosstranscribe}, pyannote Community-1~\citep{pyannote2025community1} (along with the commercial configurations pyannoteAI Live-1 and Precision-2), SUPlime~\citep{rewayai2026suplime}, VibeVoice-ASR~\citep{peng2026vibevoiceasr}, NeMo Clustering~\citep{park2022msdd, park2022nemodiar}, and Gemini~3.5 Transcribe~\citep{google2026gemini35transcribe}.

For each recording, we summed the durations of missed speech, false alarms, and speaker confusion errors, dividing by total reference speaking time across all speakers to compute Diarization Error Rate (DER). Evaluation accounted for overlapping speech and used a 0.25~s collar at turn boundaries. DER was averaged across recordings. Results are shown in Table~\ref{tab:fd_data_diar_all}.

\begin{table}[!ht]
    \centering
    \caption{Diarization errors as a percentage of total speech time. Primary and secondary diarization models are highlighted in bold.}
    \label{tab:fd_data_diar_all}
    \small
    \begin{tabular}{@{}lcccc@{}}
        \toprule
        System & \shortstack{Missed\\speech $\downarrow$} & \shortstack{False\\alarm $\downarrow$} & \shortstack{Speaker\\confusion $\downarrow$} & \shortstack{Total error\\(DER) $\downarrow$} \\
        \midrule
        \textbf{Sortformer v2.1} (primary pass) & 2.56 & 2.65 & 1.44 & 6.66 \\
        \textbf{Nemotron 3} BF16 (fragment check) & 3.35 & 2.53 & 1.03 & 6.91 \\
        \midrule
        \multicolumn{5}{@{}l}{\textit{Other systems and configurations, alphabetical}} \\
        3D-Speaker & 1.44 & 2.88 & 1.74 & 6.07 \\
        DiariZen v2 & 2.55 & 2.76 & 1.07 & 6.38 \\
        Gemini 3.5 Transcribe & 6.23 & 1.60 & 9.75 & 17.58 \\
        LS-EEND & 9.86 & 3.59 & 19.34 & 32.79 \\
        MOSS-Transcribe-Diarize & 19.48 & 1.21 & 3.73 & 24.43 \\
        NeMo Clustering & 1.08 & 3.09 & 1.69 & 5.86 \\
        Nemotron 3 (FP32) & 3.38 & 2.54 & 1.03 & 6.95 \\
        pyannote Community-1 & 0.79 & 3.23 & 1.99 & 6.01 \\
        pyannoteAI Live-1 & 2.12 & 3.28 & 2.61 & 8.01 \\
        pyannoteAI Precision-2 & 2.44 & 2.60 & 1.07 & 6.11 \\
        Sortformer v2.1 (ONNX) & 2.03 & 3.05 & 1.90 & 6.98 \\
        SUPlime & 2.53 & 2.84 & 1.02 & 6.40 \\
        SUPlime Large & 1.84 & 2.87 & 1.03 & 5.74 \\
        VibeVoice-ASR & 0.93 & 3.39 & 1.47 & 5.79 \\
        \bottomrule
    \end{tabular}
\end{table}

Compared to Nemotron~3 BF16, Sortformer~v2.1 missed less speech but confused speakers more often. SUPlime Large achieved the lowest DER. For long recordings, speed also matters: on a single RTX~5070, processing the five recordings took 649~s with SUPlime Large (DER 5.74\%) versus 21~s with Sortformer~v2.1 in ONNX format (DER 6.98\%). In a separate NeMo test with post-processing, the DER difference was small (6.75\% for Nemotron~3 vs.\ 6.83\% for Sortformer).

\subsection{Speech--Music Separation}
\label{app:music-sep}

Background music can leak onto both tracks during speech separation. We compared five systems on three 30~s audio excerpts: BS-RoFormer~\citep{lu2024bsroformer}, HTDemucs~\citep{rouard2023htdemucs}, DBS-BSRNN and DBS-TIGER~\citep{zhang2026dbs}, and AudioGhost~\citep{0x0funky2025audioghost} based on \mbox{SAM-Audio} Large~\citep{shi2025samaudio}. On each 10~s segment, the PANNs Cnn14 detector~\citep{kong2020panns} estimated residual music presence in the separated speech, while UTMOS22~\citep{saeki2022utmos} predicted speech quality on a 1--5 scale. Scores were averaged first over segments and then over recordings. Results are reported in Tables~\ref{tab:fd_data_music} and~\ref{tab:fd_data_listening}.

\begin{table}[!ht]
    \centering
    \caption{Residual music and speech quality.}
    \label{tab:fd_data_music}
    \small
    \setlength{\tabcolsep}{8pt}
    \begin{tabular}{@{}lcc@{}}
        \toprule
        Processing & Music (PANNs) $\downarrow$ & Speech quality (UTMOS22) $\uparrow$ \\
        \midrule
        Original recording & 0.922 & 1.82 \\
        \textbf{BS-RoFormer} & 0.034 & 2.54 \\
        Demucs (htdemucs) & 0.043 & 2.40 \\
        DBS-BSRNN & 0.043 & 2.46 \\
        DBS-TIGER & 0.034 & 2.42 \\
        AudioGhost (extract speech) & 0.035 & 2.36 \\
        AudioGhost (remove music) & 0.612 & 2.01 \\
        \bottomrule
    \end{tabular}
\end{table}

\begin{table}[!ht]
    \centering
    \caption{Blind listening comparison of music removal systems. One listener rated each pair on three excerpts.}
    \label{tab:fd_data_listening}
    \small
    \begin{tabular}{@{}llccc@{}}
        \toprule
        First model & Second model & First preferred & Tie & Second preferred \\
        \midrule
        BS-RoFormer & Demucs & 0 & 3 & 0 \\
        Demucs & DBS-BSRNN & 1 & 2 & 0 \\
        BS-RoFormer & AudioGhost, ``extract speech'' & 2 & 1 & 0 \\
        BS-RoFormer & AudioGhost, ``remove music'' & 3 & 0 & 0 \\
        \bottomrule
    \end{tabular}
\end{table}

BS-RoFormer and DBS-TIGER tied on residual music score, while BS-RoFormer achieved a higher UTMOS22 speech quality score (Table~\ref{tab:fd_data_music}). In the blind comparison between BS-RoFormer and Demucs, the listener reported no difference on any of the three pairs (Table~\ref{tab:fd_data_listening}). Only automatic metrics are available for DBS-TIGER. Conclusions are limited to three recordings.

\subsection{Speech Separation}
\label{app:speech-sep}

To tune and compare separation systems, we constructed 31 dialogues from recorded utterances with two known ground-truth tracks (21 in Russian and 10 in English). We mixed the tracks to a single channel and re-separated them, matching output tracks to ground-truth tracks by spectral similarity once per dialogue. Spectral distortion was measured on 319 overlapping speech regions. On intervals dominated by a single speaker, we checked whether that speaker's voice remained on the correct track. The main benchmark compared MossFormer2~\citep{zhao2024mossformer2}, DAVE (TIGER-M)~\citep{zhou2026dave}, PS4~\citep{ning2026ps4}, and TIGER-speech~\citep{xu2025tiger}.

We compared magnitude spectra using 32~ms windows with a 10~ms hop and measured scale-invariant signal-to-distortion ratio (SI-SDR). Percentage spectral error was computed as $100/(1+10^{s/10})$, where $s$ denotes the median SI-SDR in decibels. A track-assignment error was counted whenever one speaker spoke alone for at least 60\% of a 2~s interval while the other speaker's track was louder; these intervals were evaluated with a 1~s step. Results are shown in Table~\ref{tab:fd_data_sep}.

\begin{table}[!ht]
    \centering
    \caption{Speech separation on 31 dialogues sampled at 16~kHz}
    \label{tab:fd_data_sep}
    \small
    \setlength{\tabcolsep}{8pt}
    \begin{tabular}{@{}lcc@{}}
        \toprule
        System & \shortstack{Spectral\\error, \% $\downarrow$} & \shortstack{Track-assignment errors\\out of 1,654 intervals $\downarrow$} \\
        \midrule
        \textbf{MossFormer2} (fine-tuned) & 1.26 & 130 \\
        MossFormer2 (original) & 3.39 & 146 \\
        DAVE (TIGER-M) & 2.92 & 114 \\
        PS4 & 23.30 & 126 \\
        TIGER-speech & 13.06 & 131 \\
        \bottomrule
    \end{tabular}
\end{table}

During overlapping speech, the fine-tuned \textbf{MossFormer2} with our modified track-assembly algorithm preserved the original speaker's spectrum most accurately; we selected it on this criterion. Because both model weights and the assembly algorithm were modified, the result reflects the combined system. DAVE placed a voice on the wrong track less often (114 errors vs.\ 130).

\paragraph{Additional experiments.}
Each experiment compared two systems on identical recordings: SR-CorrNet-SS~\citep{shin2026srcorrnet}, TF-Locoformer~\citep{saijo2024tflocoformer}, USEF-TSE (USEF-TFGridNet)~\citep{zeng2025useftse}, SoloSpeech~\citep{wang2025solospeech}, DialogueSidon~\citep{nakata2026dialoguesidon}, and SAM-Audio Large~\citep{shi2025samaudio}. Because frequency bands, dialogue sets, or evaluation metrics differed across experiments, error rates are comparable only within each row (Table~\ref{tab:fd_data_pairs}).

\begin{table}[!ht]
    \centering
    \caption{Pairwise speech separation comparisons against the original MossFormer2 in terms of spectral error. For SAM Audio, error was evaluated in the waveform domain.}
    \label{tab:fd_data_pairs}
    \small
    \begin{tabular}{@{}lcc@{}}
        \toprule
        Model and test condition & Model error $\downarrow$ & MossFormer2 error $\downarrow$ \\
        \midrule
        SR-CorrNet-SS, bandwidth up to 4~kHz & 20.22\% & 3.12\% \\
        TF-Locoformer, bandwidth up to 4~kHz & 19.32\% & 3.12\% \\
        USEF-TSE (USEF-TFGridNet), bandwidth up to 4~kHz & 19.54\% & 3.12\% \\
        SoloSpeech, 10 dialogues & 6.98\% & 4.89\% \\
        DialogueSidon, full dialogue incl.\ non-overlapping speech & 30.8\% & 9.0\% \\
        SAM Audio large, 10 dialogues, waveform comparison & 50.0\% & 43.6\% \\
        \bottomrule
    \end{tabular}
\end{table}

\subsection{Voice Activity Detection and Short Responses}
\label{app:vad}

On five Russian recordings with speaker annotations and 28 English phone conversations, we compared Silero VAD~\citep{silero2021vad} and Frontia~v2.3~\citep{espnet2026frontia}, measuring the fraction of missed speech time and the fraction of annotated pauses falsely flagged as speech. For the phone conversations, we took the first two minutes of each channel. On the English recordings, we separately checked 230 backchannels and filled pauses lasting 0.1 to 0.8~s with at least 0.15~s of annotated silence on each side. An event was counted as detected if a single detector speech interval covered at least half of its duration.

\begin{table}[!ht]
    \centering
    \caption{Voice activity detection. Misses are measured as a percentage of speech duration, false alarms as a percentage of pause duration. The last column shows the number of detected short events.}
    \label{tab:fd_data_vad}
    \small
    \begin{tabular}{@{}lccccc@{}}
        \toprule
        & \multicolumn{2}{c}{Russian, \%} & \multicolumn{2}{c}{English, \%} & Backchannels \& fillers \\
        \cmidrule(lr){2-3}\cmidrule(lr){4-5}
        Detector and threshold & Miss $\downarrow$ & False speech $\downarrow$ & Miss $\downarrow$ & False speech $\downarrow$ & Out of 230 $\downarrow$ \\
        \midrule
        \textbf{Silero VAD}, 0.50 & 3.00 & 19.58 & 1.59 & 45.03 & 218 \\
        Frontia v2.3, 0.60 & 1.78 & 39.31 & 2.04 & 59.36 & 203 \\
        Frontia v2.3, tuned & 4.90 & 19.53 & 8.28 & 43.31 & 161 \\
        \bottomrule
    \end{tabular}
\end{table}

Frontia's threshold was tuned to match Silero's false-alarm rate. For each Russian recording, the threshold was selected on the other four recordings (ranging from 0.735 to 0.780); for English, it was tuned on 12 separate conversations (0.85). At comparable false-alarm rates, \textbf{Silero VAD} missed less speech on both languages and detected 218 of 230 short events versus 161 for Frontia (Table~\ref{tab:fd_data_vad}).

\subsection{Laughter Detection}
\label{app:laughter}

Laughter can accompany speech or substitute for a brief response. To detect laughter, we compared four detectors: Surround Sound~\citep{bar2026surround}, \citet{omine2024robust}, PANNs Cnn14~\citep{kong2020panns}, and \citet{gillick2021robust}. We also evaluated the intersection of Surround Sound and \citet{omine2024robust}, retaining only overlapping detections from both models. Precision measures the fraction of confirmed detections, and recall measures the fraction of found episodes, using a 0.25~s boundary collar.

Across 30 Russian fragments, a listener confirmed 42 episodes among the detections produced by the four models (this recall estimate does not account for laughter missed by all systems). For English, we used independent annotations of 3,572 episodes from 300 phone conversations. For \citet{gillick2021robust}, we manually verified 58 of 62 detections on Russian; because those English recordings were part of its training data, it was excluded from the English benchmark.

\begin{table}[!ht]
    \centering
    \caption{Laughter detection. For the combined detector, the first threshold corresponds to Surround Sound and the second to \citet{omine2024robust}.}
    \label{tab:fd_data_laughter}
    \small
    \begin{tabular}{@{}lccccc@{}}
        \toprule
        & & \multicolumn{2}{c}{Russian, \%} & \multicolumn{2}{c}{English, \%} \\
        \cmidrule(lr){3-4}\cmidrule(lr){5-6}
        Detector & Threshold & Precision $\uparrow$ & Recall $\uparrow$ & Precision $\uparrow$ & Recall $\uparrow$ \\
        \midrule
        PANNs Cnn14 & 0.20 & 100.0 & 16.7 & 96.8 & 1.4 \\
        \citet{gillick2021robust} & 0.50 & 53.4 & 73.8 & --- & --- \\
        \citet{omine2024robust} & 0.50 & 64.4 & 85.7 & 58.1 & 78.5 \\
        Surround Sound & 0.725 & 76.9 & 69.0 & 68.7 & 79.2 \\
        Surround Sound & 0.85 & 87.1 & 64.3 & 82.3 & 71.6 \\
        \textbf{Surround Sound and \citet{omine2024robust}} & 0.85 and 0.90 & 92.3 & 57.1 & 94.0 & 63.4 \\
        \bottomrule
    \end{tabular}
\end{table}

On English recordings, combining the two detectors raised precision from 82.3\% to 94.0\% compared to Surround Sound alone, while recall dropped from 71.6\% to 63.4\% (Table~\ref{tab:fd_data_laughter}). PANNs achieved even higher precision, but detected only 1.4\% of English laughter episodes.

\subsection{Speech Recognition}
\label{app:asr}

To evaluate continuous speech recognition, we compared 22 configurations on 174 fragments: the GigaAM family~\citep{kutsakov2025gigaam,aisage2026gigaamv4}, CrisperWhisper~2.0~\citep{wagner2026crisperwhisper2}, Nemotron~3.5 Transcribe~\citep{nvidia2026nemotron35transcribe}, Parakeet TDT~0.6B~v3~\citep{nvidia2025parakeetv3}, Qwen3-ASR~\citep{shi2026qwen3asr}, Voxtral Mini~4B Realtime~\citep{mistral2026voxtral}, Whisper~\citep{radford2023whisper, openai2023whisperv3, openai2024whisperv3turbo} under faster-whisper~\citep{systran2023fasterwhisper} and WhisperX~\citep{bain2023whisperx}, and WhisperDRZ~\citep{fluxions2026whisperdrz}. We manually transcribed 87 Russian fragments from nine recordings and 43 English fragments; for the remaining 44 English fragments, automatic transcripts from Deepgram Nova-3~\citep{deepgram2025nova3} served as the reference (which may themselves contain errors).

Both reference and hypothesis transcripts were lowercased, numbers were spelled out, and punctuation and non-speech tags were stripped. Russian ``\ru{ё}'' was normalized to ``\ru{е}'', and English apostrophes were removed without spaces. For CrisperWhisper, ``uh'' and ``um'' were retained. For each fragment, we computed the minimum number of substitutions, deletions, and insertions required to align hypothesis to reference. Word Error Rate (WER) divided total word-level edits by total reference words; Character Error Rate (CER) did the same at the character level, including spaces between words. Overall scores summed edits and reference lengths across both languages before dividing. Results are reported in Table~\ref{tab:fd_data_asr}.

\begin{table}[!ht]
    \centering
    \caption{WER and CER on 174 fragments (8,206 words and 45,033 characters). Boldface marks the lowest error in each column.}
    \label{tab:fd_data_asr}
    \small
    \setlength{\tabcolsep}{5pt}
    \begin{tabular}{@{}lcccccc@{}}
        \toprule
        & \multicolumn{2}{c}{Russian} & \multicolumn{2}{c}{English} & \multicolumn{2}{c}{Both languages} \\
        \cmidrule(lr){2-3}\cmidrule(lr){4-5}\cmidrule(lr){6-7}
        Recognizer & WER, \% $\downarrow$ & CER, \% $\downarrow$ & WER, \% $\downarrow$ & CER, \% $\downarrow$ & WER, \% $\downarrow$ & CER, \% $\downarrow$ \\
        \midrule
        CrisperWhisper 2.0 Large & 9.75 & 4.83 & 13.31 & \textbf{9.55} & 11.20 & 6.51 \\
        CrisperWhisper 2.0 Turbo & 41.92 & 36.97 & 15.52 & 11.45 & 31.16 & 27.91 \\
        GigaAM Multilingual Large · CTC & 7.73 & 4.31 & 35.23 & 27.75 & 18.94 & 12.63 \\
        GigaAM Multilingual · CTC & 8.91 & 4.56 & 34.87 & 24.74 & 19.49 & 11.73 \\
        GigaAM Multilingual-v2 RNNT (e2e) & \textbf{5.74} & \textbf{3.10} & 15.25 & 11.13 & 9.61 & \textbf{5.95} \\
        GigaAM-v4 RNNT (e2e) & 6.36 & 3.37 & 16.51 & 12.67 & 10.49 & 6.67 \\
        Nemotron 3.5 AD-IQ4\_NL & 6.38 & 3.49 & 13.85 & 10.91 & 9.42 & 6.13 \\
        Nemotron 3.5 BF16 (native) & 6.77 & 3.76 & 13.13 & 10.21 & 9.36 & 6.05 \\
        Nemotron 3.5 FP8 (native) & 6.58 & 3.79 & 13.13 & 10.23 & 9.25 & 6.07 \\
        Nemotron 3.5 Q8\_0 & 6.21 & 3.57 & 13.55 & 10.60 & \textbf{9.20} & 6.07 \\
        Parakeet TDT 0.6B v3 & 11.76 & 5.67 & 20.01 & 14.84 & 15.12 & 8.92 \\
        Qwen3-ASR 0.6B & 12.98 & 5.91 & \textbf{12.92} & 9.61 & 12.95 & 7.23 \\
        Qwen3-ASR 1.7B & 8.82 & 4.01 & 14.00 & 10.88 & 10.93 & 6.45 \\
        Voxtral Mini 4B Realtime & 8.02 & 4.16 & 17.97 & 14.04 & 12.08 & 7.67 \\
        Whisper base · faster-whisper & 19.27 & 8.80 & 22.01 & 16.60 & 20.39 & 11.57 \\
        Whisper large-v3 · faster-whisper & 6.97 & 3.70 & 18.78 & 15.45 & 11.78 & 7.87 \\
        Whisper large-v3-turbo · faster-whisper & 7.05 & 3.59 & 18.21 & 14.77 & 11.60 & 7.56 \\
        Whisper medium · faster-whisper & 8.56 & 4.14 & 18.66 & 15.16 & 12.67 & 8.05 \\
        Whisper small · faster-whisper & 10.63 & 5.16 & 19.62 & 15.80 & 14.29 & 8.94 \\
        WhisperDRZ large-v3 & 8.84 & 4.50 & 28.80 & 23.90 & 16.98 & 11.39 \\
        WhisperX · large-v3 & 7.71 & 4.54 & 19.95 & 16.36 & 12.70 & 8.74 \\
        WhisperX · large-v3-turbo & 7.16 & 3.80 & 20.04 & 16.14 & 12.41 & 8.18 \\
        \bottomrule
    \end{tabular}
\end{table}

The reference set contains 8,206 words: 4,862 in Russian and 3,344 in English. On Russian, \textbf{GigaAM Multilingual-v2 RNNT} led on both metrics (Table~\ref{tab:fd_data_asr}). On English, Qwen3-ASR~0.6B achieved the lowest WER, while CrisperWhisper~2.0 Large outperformed it on CER. Across both languages combined, \textbf{Nemotron~3.5 Q8\_0} achieved the best WER (9.20\%), and GigaAM led on CER (5.95\%).

\paragraph{Extended English set.}
To further evaluate the robustness of the leading multilingual models (Nemotron~3.5 and Qwen3-ASR~0.6B) on English dialogues with overlapping speech, we added 274 new fragments to the original 87, yielding 361 fragments from 286 conversations (242 manually transcribed and 119 automatically transcribed by Deepgram Nova-3). The BF16 variant in this test used the NeMo implementation.

\begin{table}[!ht]
    \centering
    \caption{Speech recognition errors on English, \%. The last two columns report WER on nested manually transcribed subsets.}
    \label{tab:fd_data_asr_en}
    \small
    \begin{tabular}{@{}lcccc@{}}
        \toprule
        System & \shortstack{WER\\all 361 $\downarrow$} & \shortstack{CER\\all 361 $\downarrow$} & \shortstack{WER\\242 manual $\downarrow$} & \shortstack{WER\\49 non-overlap $\downarrow$} \\
        \midrule
        Nemotron 3.5 Q8\_0 & 16.61 & 13.68 & 20.67 & 4.11 \\
        Nemotron 3.5 BF16 (NeMo) & 16.80 & 13.93 & 21.01 & 4.18 \\
        Qwen3-ASR 0.6B & 17.32 & 13.70 & 21.54 & 8.02 \\
        \bottomrule
    \end{tabular}
\end{table}

In 49 of the 242 manually transcribed fragments, the interlocutor was silent throughout the entire phrase and for 0.25~s before and after it. On the extended set, Nemotron~3.5 Q8\_0 achieved the lowest WER (Table~\ref{tab:fd_data_asr_en}), though the difference versus Qwen3-ASR~0.6B is not statistically significant: paired bootstrap over conversations (20,000 resamples) yielded a 95\% confidence interval for the WER difference (Q8\_0 minus Qwen) of $-2.05$ to $0.68$ percentage points.

\end{document}